\documentclass[aps,prd,reprint,floatfix,superscriptaddress,preprintnumbers]{revtex4-2}

\usepackage{graphicx}
\usepackage{booktabs}
\usepackage{amssymb,bm,mathrsfs,bbm,amscd}
\usepackage[tbtags]{amsmath}
\usepackage{lastpage}
\usepackage{lineno}
\usepackage{ifpdf}
\usepackage{ctex}
\usepackage{multirow}

\usepackage{soul}
\setstcolor{red}
\usepackage{cancel}

\usepackage[authormarkup=superscript]{changes}
\definechangesauthor[name={Zhang}, color=blue]{Z}
\definechangesauthor[name={sjc}, color=red]{s}
\allowdisplaybreaks

\usepackage[colorlinks,linkcolor=blue,urlcolor=blue,citecolor=blue,anchorcolor=blue,pdfborder=000,
pdftitle={2612.bb6q},
pdfcreator=RevTeX4-2, pdfproducer=XeLaTeX]{hyperref}

\ifpdf
\else
\fi

\begin{document}
\renewcommand{\tablename}{TABLE}
\renewcommand{\thetable}{\Roman{table}}
\renewcommand{\figurename}{FIG.}

%\title{Six-quark candidates in double-bottom baryon-baryon and hidden-bottom baryon-antibaryon systems}
\title{Near-threshold molecular candidates in double-bottom dibaryon
and hidden-bottom baryon-antibaryon systems}

\author{Xin-Hui Zhang}
\email[]{19819064008@henu.edu.cn} 
\affiliation{School of Physics and Electronics, Henan University, Kaifeng 475004, China}

\author{Guang-Hui Luo}
\email[]{lghhenu@henu.edu.cn} 
\affiliation{School of Physics and Electronics, Henan University, Kaifeng 475004, China}

%\author{......}
%\email[]{------} 
%\affiliation{------}

%\author{......}
%\email[]{------} 
%\affiliation{------}

\author{Jingya Zhu}
\email[Corresponding author:]{zhujy@henu.edu.cn} 
\affiliation{School of Physics and Electronics, Henan University, Kaifeng 475004, China}

\begin{abstract}
We use a one-boson-exchange (OBE) model to search for near-threshold bound states and resonances in double-bottom dibaryon and hidden-bottom baryon-antibaryon systems.
%%%We investigate possible six-quark molecular states in double-bottom dibaryon systems and hidden-bottom baryon-antibaryon systems using a phenomenological one-boson-exchange (OBE) model constrained by heavy-quark symmetry and chiral symmetry. 
We solve the Schr\"odinger equation by combining the Gaussian
expansion method with complex scaling. Our calculations yield a bound-state
candidate below threshold in each of two systems: $\Lambda_b\Sigma_b$ with
$I(J^P)=1(0^+)$ and $\Lambda_b\bar{\Sigma}_b$ with
$I^G(J^{PC})=1^+(0^{--})$. For $I(J^P)=1(1^+)$, the coupled
$\Lambda_b\Sigma_b$, $\Lambda_b\Sigma_b^{*}$, and $\Sigma_b\Sigma_b$
channels support a bound-state candidate below the lowest threshold,
dominated by $\Lambda_b\Sigma_b$. In the cutoff scan, we find two resonance poles near 
the higher thresholds. Their dominant components are $\Lambda_b\Sigma_b^{*}$
and $\Sigma_b\Sigma_b$, respectively. For $I^G(J^{PC})=1^+(1^{--})$,
the coupled $\Lambda_b\bar{\Sigma}_b$, $\Lambda_b\bar{\Sigma}_b^{*}$,
and $\Sigma_b\bar{\Sigma}_b$ channels support a subthreshold bound-state
candidate dominated by $\Lambda_b\bar{\Sigma}_b$ and a near-threshold
resonance candidate dominated by the $\Sigma_b\bar{\Sigma}_b$
channel. These results depend on the OBE model, the choice of cutoff
parameter, and the approximation of treating the constituent baryons as
stable. Because the calculation does not explicitly include the three-body
pion-emission cut associated with $\Sigma_b^{(*)}\to\Lambda_b\pi$, the
widths of the resonance poles should be interpreted as effective widths
within the present two-body coupled-channel framework. Taken together, the
pole positions, channel compositions, root-mean-square radii, and cutoff
dependence support the interpretation of these structures as double-bottom
and hidden-bottom six-quark molecular candidates within this model. These
predictions may help guide future searches for exotic hadronic molecules
at LHCb.
\end{abstract}


%%%\pacs{}
%%%\footnotetext[0]{\hspace*{-3mm}\raisebox{0.3ex}{$\scriptstyle\copyright$}2013
%%%Chinese Physical Society and the Institute of High Energy Physics of the Chinese Academy of Sciences and the Institute of Modern Physics of the Chinese Academy of Sciences and IOP Publishing Ltd}

\maketitle

\section{INTRODUCTION}
\label{sec:intro}
Exotic hadron spectroscopy has advanced rapidly since the Belle Collaboration
discovered the $X(3872)$ in 2003~\cite{Belle:2003nnu}. The Belle, BaBar,
BESIII, and LHCb collaborations, among others, have observed a range of
exotic hadron candidates, including the
$X(3872)$~\cite{BaBar:2004oro,Godfrey:2008nc,Swanson:2006st,Faccini:2012zv},
the $Y(4260)$~\cite{Belle:2007dxy}, and
the $Z^{+}(4430)$~\cite{Belle:2007hrb}.
Some of these candidates are difficult to accommodate as conventional
$q\bar{q}$ mesons or $qqq$ baryons.

Various theoretical approaches have been developed
to investigate the spectra and internal structures
of heavy multiquark states~\cite{Zhu:2019iwm,Zhu:2015bba,Yin:2026zbj}.

Many candidates have masses close to the thresholds of pairs of heavy-flavor
hadrons. This proximity motivates a molecular interpretation in which the
constituent hadrons are held together by the residual strong interaction.
For example, the mass of the $X(3872)$ 
%\cite{BaBar:2004oro,Godfrey:2008nc,Swanson:2006st,Faccini:2012zv}
lies exceptionally close to the $D^{0}\bar{D}^{*0}$ threshold. The
$X(3872)$ has therefore been widely discussed as a candidate for a
$D^{0}\bar{D}^{*0}+D^{*0}\bar{D}^{0}$ molecule~\cite{Tornqvist:2004qy}.
The hadronic molecular picture~\cite{Chen:2016qju,Liu:2019zoy,Lebed:2016hpi,Dong:2017gaw,Richard:2016eis,Jaffe:2004ph,Anselmino:1992vg}
thus offers a framework for understanding the internal structure of exotic
hadrons. It also provides a natural starting point for investigating
whether the residual strong interaction can bind two baryons into a
molecular state.

Hadronic molecules are generally understood as loosely bound states in which two or more
hadrons serve as the effective degrees of freedom. The dynamics of coupled
two-hadron channels near threshold has attracted considerable attention
in recent years~\cite{Guo:2017jvc,Hosaka:2016pey,Olsen:2017bmm}. Studies of
these dynamics help map out the exotic hadron spectrum, clarify the
internal structure of hadrons, and guide experimental searches.

In the meson-meson sector, the BESIII and Belle collaborations both
observed the charged exotic hadron candidate $Z_c(3900)$ in
2013~\cite{BESIII:2013ris,Belle:2013yex}. Its proximity to the threshold
for the $D\bar{D}^{*}$ channel and its charge conjugate has motivated its
interpretation as a possible isovector counterpart of the
$X(3872)$~\cite{Voloshin:2013dpa}. In 2021, the LHCb Collaboration
observed the doubly charmed tetraquark $T_{cc}^{+}$ in the
$D^{0}D^{0}\pi^{+}$ invariant mass spectrum~\cite{LHCb:2021auc,LHCb:2021vvq}.
The hadronic molecular interpretation of $T_{cc}^{+}$
and its bottom-flavor partners has also been
investigated~\cite{Ren:2021dsi}.
Recent studies have further explored possible
double-bottom and hidden-bottom molecular tetraquarks
within the OBE framework~\cite{Su:2025toa}.

In the baryon-meson sector, LHCb reported evidence for the $P_{cs}(4459)^0$
in the $J/\psi\Lambda$ invariant mass spectrum~\cite{LHCb:2020jpq}. This
state may couple strongly to the $\bar{D}^{(*)}\Xi_c^{(\prime,*)}$
channels~\cite{Chen:2021tip,Zhu:2021lhd}.

These examples illustrate how the hadronic molecular picture provides a common framework for describing near-threshold structures in both meson-meson and baryon-meson systems. A natural extension is to investigate possible six-quark molecules in double-bottom baryon-baryon systems and hidden-bottom baryon-antibaryon systems~\cite{Chen:2013sba,Chen:2011cta,Li:2012bt,Lee:2011rka,Ali:2017jda,Nielsen:2009uh,Esposito:2014rxa,Bicudo:2022cqi}. 
%%%At a given relative momentum, the large reduced mass of these systems lowers the relative kinetic energy and thus favors binding through the residual strong interaction~\cite{Chen:2013sba, Chen:2011cta, Li:2012bt, Lee:2011rka, Ali:2017jda, Nielsen:2009uh, Korner:1994nh, Kiselev:2001fw, Crede:2013kia, Hammer:2019poc, Epelbaum:2005pn}.

The deuteron, a loosely bound state of a proton and a neutron, is a
classic example of a hadronic molecule in nuclear physics. In the
meson-exchange picture, the exchange of color-singlet mesons accounts
for much of the nuclear force between the two nucleons. The tensor force
mixes the $S$- and $D$-wave components of the deuteron wave function,
and this mixing is essential to describing its structure. The deuteron
thus illustrates the importance of both meson exchange and partial-wave
mixing in loosely bound baryon-baryon systems.

The one-boson-exchange (OBE)
model~\cite{Machleidt:1987hj,Machleidt:2000ge,Nagels:1975fb,Chen:2016spr,Machleidt:2011zz,Epelbaum:2008ga}
provides a well-established framework for constructing effective potentials
from meson exchange. It can also be used to study the residual strong
interaction between heavy baryons. In this work, we use the OBE model to
construct effective potentials constrained by heavy-quark symmetry and
chiral symmetry. We consider the coupled channels $\Lambda_b\Sigma_b$,
$\Lambda_b\Sigma_b^{*}$, and $\Sigma_b\Sigma_b$ in the double-bottom
sector and the coupled channels $\Lambda_b\bar{\Sigma}_b$,
$\Lambda_b\bar{\Sigma}_b^{*}$, and $\Sigma_b\bar{\Sigma}_b$ in the
hidden-bottom sector. We solve the coupled-channel Schr\"odinger equation
by combining the Gaussian expansion method with complex scaling. We
examine whether these systems support six-quark molecular candidates in
the form of bound states below threshold or resonances near
threshold \cite{Yamaguchi:2019vea}.

Since Jaffe proposed the $H$ dibaryon in 1977~\cite{Jaffe:1976yi,Clement:2016vnl}, compact six-quark states and dibaryon molecules have remained important subjects of research in hadron physics~\cite{Froemel:2004ea, Julia-Diaz:2004ict, ExHIC:2017smd, Capstick:2000qj, Hosaka:2016ypm}.
Systems involving $\Lambda\Lambda$ and $\Sigma\Sigma$ channels are of particular theoretical interest. Lattice QCD calculations have also been performed
for the doubly charmed $\Lambda_c\Lambda_c$
system~\cite{Geng:2024dpk}.
%%%At a given relative momentum, the larger reduced mass of a heavy-baryon pair lowers its relative kinetic energy and thus favors binding. 
A key kinematic feature of these heavy systems is that, at a given relative momentum, the large reduced mass lowers the relative kinetic energy and thus favors binding through the residual strong interaction \cite{Korner:1994nh,Kiselev:2001fw,Crede:2013kia,Hammer:2019poc,Epelbaum:2005pn}. 
Exotic hadrons containing bottom quarks remain less
thoroughly explored than charmonium-like states
\cite{Brambilla:2019esw, Brambilla:2010cs,
Hosaka:2016pey, Yuan:2022lxf, Esposito:2016noz,
Klempt:2009pi}.
Nevertheless, theoretical studies of the spectra
and production of fully-heavy tetraquarks have
also explored configurations containing bottom
quarks~\cite{Zhu:2020xni}.

%%%Motivated by these considerations, we perform a systematic coupled-channel analysis of two systems. For the double-bottom baryon-baryon system with $I(J^P)=1(1^+)$, we include the $\Lambda_b\Sigma_b$, $\Lambda_b\Sigma_b^{*}$, and $\Sigma_b\Sigma_b$ channels. For the hidden-bottom baryon-antibaryon system with $I^G(J^{PC})=1^{+}(1^{--})$, we include the $\Lambda_b\bar{\Sigma}_b$, $\Lambda_b\bar{\Sigma}_b^{*}$, and $\Sigma_b\bar{\Sigma}_b$ channels.
%%%Motivated by these considerations, we perform a systematic coupled-channel analysis of the four systems listed in Table~\ref{tab:channel}. The channel content and partial-wave basis of each system are specified there and are not repeated here; the physical motivation for retaining the $\Lambda_b\Sigma_b^{(*)}$ and $\Sigma_b\Sigma_b$ channels, and their hidden-bottom counterparts, has been given above.
We study the four systems listed in Table~\ref{tab:channel}, which specifies the channels and partial waves retained in each calculation.

We use the Gaussian expansion method~\cite{Dabrowski:1990bu,Hiyama:2018ivm}
to search for bound states and complex
scaling~\cite{Myo:2014ypa,Balslev:1971vb,Mizusaki:2014pxa,Guo:2019twa} to
locate and analyze resonance poles near threshold. To assess the molecular
character of the resulting structures, we examine the binding energies
and root-mean-square radii of bound states, the probabilities of their
dominant channel components, and the stability of the pole positions as
the model parameters
vary~\cite{Guo:2017jvc,Liu:2024uxn,Chen:2022asf,Guo:2019twa,Dong:2017gaw,Hyodo:2013nka,Mai:2022eur}.
Within the one-boson-exchange model and over the parameter range
considered here, this phenomenological analysis aims to guide
experimental searches for these near-threshold
structures~\cite{Meng:2022ozq,Briceno:2017max}.

In Sec.~\ref{sec:form}, we present the theoretical formalism, including the relevant
Lagrangians, coupling constants, and isospin factors, and then describe
how we construct the effective interaction potentials. In Sec.~\ref{sec:result}, we
present and discuss our results for two coupled-channel systems. The
double-bottom baryon-baryon system with $I(J^P)=1(1^+)$ comprises the
$\Lambda_b\Sigma_b$, $\Lambda_b\Sigma_b^{*}$, and $\Sigma_b\Sigma_b$
channels. The hidden-bottom baryon-antibaryon system with
$I^G(J^{PC})=1^{+}(1^{--})$ comprises the $\Lambda_b\bar{\Sigma}_b$,
$\Lambda_b\bar{\Sigma}_b^{*}$, and $\Sigma_b\bar{\Sigma}_b$ channels.
In Sec.~\ref{sec:sum}, we summarize our findings.

\section{FORMALISM}
\label{sec:form}

%%%To search for dibaryon molecules containing bottom quarks and for related structures in coupled baryon channels, we use the one-boson-exchange (OBE) model~\cite{Machleidt:1987hj,Machleidt:2000ge,Nagels:1975fb,Chen:2016spr,Machleidt:2011zz,Epelbaum:2008ga} to investigate bound states and resonances systematically in both baryon-baryon and baryon-antibaryon systems. In the single-channel calculations, we treat $\Lambda_b\Sigma_b$ with $I(J^P)=1(0^+)$ and $\Lambda_b\bar{\Sigma}_b$ with $I^G(J^{PC})=1^+(0^{--})$ separately. In the double-bottom sector with $I(J^P)=1(1^+)$, we couple the $\Lambda_b\Sigma_b$, $\Lambda_b\Sigma_b^{*}$, and $\Sigma_b\Sigma_b$ channels. In the hidden-bottom sector with $I^G(J^{PC})=1^+(1^{--})$, we couple the $\Lambda_b\bar{\Sigma}_b$, $\Lambda_b\bar{\Sigma}_b^{*}$, and $\Sigma_b\bar{\Sigma}_b$ channels.

To search for dibaryon molecules containing bottom quarks and for related structures in coupled baryon channels, we use the one-boson-exchange (OBE) model to investigate bound states and resonances systematically in both baryon-baryon and baryon-antibaryon systems. Tab.~\ref{tab:channel} summarizes the four systems considered: two single-channel cases, $\Lambda_b\Sigma_b$ with $I(J^P) = 1(0^+)$ and $\Lambda_b\bar{\Sigma}_b$ with $I^G(J^{PC}) = 1^+(0^{--})$, and two three-channel cases, the double-bottom $I(J^P) = 1(1^+)$ system and the hidden-bottom $I^G(J^{PC}) = 1^+(1^{--})$ system. In the following we construct the OBE potentials for these systems and solve the resulting single- and coupled-channel Schr\"odinger equations.

Within each coupled-channel sector, the channels share the same isospin
and total angular momentum and can couple through light-meson exchange.
Near threshold, the $S$-wave interaction typically dominates, and the
tensor force can mix $S$ and $D$ waves~\cite{Yamaguchi:2019vea,Guo:2017jvc}.
Accordingly, in the $J=1$ coupled-channel calculations, we retain the
${}^{3}S_{1}$ and ${}^{3}D_{1}$ partial waves as the principal components
of the basis.

In both the $\Lambda_b\Sigma_b^{*}$ and $\Lambda_b\bar{\Sigma}_b^{*}$
channels, the constituent spins $1/2$ and $3/2$ can couple to a total
spin of $S=1$ or $S=2$. For $J=1$, angular momentum coupling therefore
allows both the ${}^{3}D_{1}$ and ${}^{5}D_{1}$ partial waves. We focus
on near-threshold candidates for loosely bound hadronic molecules, whose
dynamics we expect to be governed primarily by the $S$-wave interaction
and by deuteron-like ${}^{3}S_{1}$--${}^{3}D_{1}$ mixing induced by the
tensor force. We retain the ${}^{3}D_{1}$ component to account for this
mixing. Both $D$ waves have the same centrifugal barrier.
We omit the ${}^{5}D_{1}$ component as a model-space truncation.
Its effect on the results remains to be assessed in a more complete
coupled-channel calculation.

In the hidden-bottom baryon-antibaryon sector, charge conjugation
interchanges the $\Lambda_b\bar{\Sigma}_b^{(*)}$ and
$\bar{\Lambda}_b\Sigma_b^{(*)}$ channel states, so neither state by
itself is an eigenstate of charge conjugation. Before assigning the
$I^{G}(J^{PC})$ quantum numbers, we therefore form linear combinations
of the neutral channel states with definite $C$ parity. We denote these
combinations as follows:
\begin{equation}
\begin{aligned}
\left[\Lambda_b\bar{\Sigma}_b^{(*)}\right]
&=
\frac{1}{\sqrt{2}}
\left(
\Lambda_b\bar{\Sigma}_b^{(*)}
-
\Sigma_b^{(*)}\bar{\Lambda}_b
\right),\\
\left\{\Lambda_b\bar{\Sigma}_b^{(*)}\right\}
&=
\frac{1}{\sqrt{2}}
\left(
\Lambda_b\bar{\Sigma}_b^{(*)}
+
\Sigma_b^{(*)}\bar{\Lambda}_b
\right) \, ,
\end{aligned}
\label{eq:C-parity-basis}
\end{equation}
where square brackets and braces denote the antisymmetric and symmetric
combinations under charge conjugation, respectively. For the hidden-bottom
systems considered here, $I=1$, so the $G$ parity of each isospin
multiplet is related to the $C$ parity of its neutral
member~\cite{Chen:2011cta,Chen:2013sba} by
\begin{equation}
G=C(-1)^I=-C.
\end{equation}
Under this convention, the neutral members of the positive-$G$ channels
with $I^{G}(J^{PC})=1^{+}(0^{--})$ and $1^{+}(1^{--})$ both correspond
to hidden-bottom baryon-antibaryon configurations with $C=-1$.
%%%Tab.~\ref{tab:channel} lists the corresponding coupled channels and their partial-wave bases.

Tab.~\ref{tab:channel} lists the systems considered here, their coupled
channels, and the corresponding partial-wave bases.
Tab.~\ref{tab:hadron_masses} lists the bottom-baryon and light-meson
masses used to specify the mass inputs of our model.

In our numerical calculations, we use the isospin-averaged
masses of the bottom baryons, taking the arithmetic
averages of the charged $\Sigma_b$ and $\Sigma_b^{*}$
masses listed in Tab.~\ref{tab:hadron_masses}.
The mass inputs are
$m_{\Lambda_b}=5619.40~\mathrm{MeV}$,
$m_{\Sigma_b}=5813.40~\mathrm{MeV}$, and
$m_{\Sigma_b^{*}}=5833.60~\mathrm{MeV}$.
These masses are used to determine the reduced masses
and the corresponding two-body thresholds.

\renewcommand{\thetable}{\Roman{table}}
\begin{table}[htbp]
\centering
\caption{\label{tab:channel}
Coupled channels for double-bottom baryon-baryon and hidden-bottom
baryon-antibaryon six-quark systems.
}
\renewcommand{\arraystretch}{1.1}
\begin{tabular}{ccc}
\hline
\hline
System ~~&~~ Channel ~~&~~ Partial wave \\
\hline
\multirow{1}{*}{$I(J^P)=1(0^+)$}
& $\Lambda_b\Sigma_b$ & ${}^{1}S_0$ \\
\hline
\multirow{3}{*}{$I(J^P)=1(1^+)$}
& $\Lambda_b\Sigma_b$ & ${}^{3}S_1/{}^{3}D_1$ \\
& $\Lambda_b\Sigma_b^*$ & ${}^{3}S_1/{}^{3}D_1$ \\
& $\Sigma_b\Sigma_b$ & ${}^{3}S_1/{}^{3}D_1$ \\
\hline
\multirow{1}{*}{$I^G(J^{PC})=1^+(0^{--})$}
& $\Lambda_b\bar{\Sigma}_b$ & ${}^{1}S_0$ \\
\hline
\multirow{3}{*}{$I^G(J^{PC})=1^+(1^{--})$}
& $\Lambda_b\bar{\Sigma}_b$ & ${}^{3}S_1/{}^{3}D_1$ \\
& $\Lambda_b\bar{\Sigma}_b^*$ & ${}^{3}S_1/{}^{3}D_1$ \\
& $\Sigma_b\bar{\Sigma}_b$ & ${}^{3}S_1/{}^{3}D_1$ \\
\hline
\hline
\end{tabular}
\end{table}

\begin{table}[htbp]
\centering

\caption{\label{tab:hadron_masses}
Reference masses of the bottom baryons and exchanged
light mesons. The experimental masses are taken from
the Particle Data Group (PDG)~\cite{ParticleDataGroup:2026mpi}.
The $\sigma$-meson mass is adopted as a model parameter.
The isospin-averaged baryon masses used in the
numerical calculations are specified in the text.
}

\renewcommand{\arraystretch}{1.1}
\setlength{\tabcolsep}{0.10cm}
\begin{tabular}{cccc}
\hline
\hline
Baryon ~~&~~ Mass (MeV) ~~&~~ Meson ~~&~~~ Mass (MeV) \\
\hline
$\Lambda_b^{0}$  &$5619.40$  &$\sigma$&$600$\\
$\Sigma_b^{+}$   &$5811.30$  &$\pi^{\pm}$&$139.57$ \\
$\Sigma_b^{-}$   &$5815.5$  & $\pi^0$&$134.98$ \\
$\Sigma_b^{*+}$  &$5832.10$  & $\eta$&$547.86$  \\
$\Sigma_b^{*-}$  &$5835.10$  & $\rho$&$775.26$  \\
$$  &$$     & $\omega$&$782.66$  \\
\hline
\hline
\end{tabular}
\end{table}

With these numerical mass inputs, the two-body
thresholds of the $\Lambda_b\Sigma_b$,
$\Lambda_b\Sigma_b^{*}$, and $\Sigma_b\Sigma_b$
channels are $11432.80$, $11453.00$, and
$11626.80~\mathrm{MeV}$, respectively.
The corresponding hidden-bottom baryon-antibaryon
channels have the same threshold masses.

\subsection{The theoretical description of double-bottom baryon-baryon and hidden-bottom baryon-antibaryon systems}

We study the four systems listed in Tab.~\ref{tab:channel}. In the
double-bottom sector, we treat $\Lambda_b\Sigma_b$ as a single channel
for $I(J^P)=1(0^+)$ and couple the $\Lambda_b\Sigma_b$,
$\Lambda_b\Sigma_b^{*}$, and $\Sigma_b\Sigma_b$ channels for
$I(J^P)=1(1^+)$. In the hidden-bottom sector, we treat
$\Lambda_b\bar{\Sigma}_b$ as a single channel for
$I^{G}(J^{PC})=1^{+}(0^{--})$ and couple the $\Lambda_b\bar{\Sigma}_b$,
$\Lambda_b\bar{\Sigma}_b^{*}$, and $\Sigma_b\bar{\Sigma}_b$ channels
for $I^{G}(J^{PC})=1^{+}(1^{--})$.

For the effective Lagrangians and the heavy-baryon
and light-meson field matrices, we follow the
heavy-quark and chiral symmetry conventions of
Ref.~\cite{Liu:2011xc}.
The construction of the coupled-channel
one-boson-exchange (OBE) potentials is guided by
Refs.~\cite{Cheng:2022vgy,Li:2012bt,Lee:2011rka}.
We impose heavy-quark
symmetry~\cite{Yan:1992gz,Casalbuoni:1996pg,Casalbuoni:1992gi,Liu:2011xc,Machleidt:1987hj,Yamaguchi:2019vea,Burdman:1992gh}
when extending this formalism to the double-bottom baryon-baryon and
hidden-bottom baryon-antibaryon six-quark systems considered here.
We first give the effective Lagrangians and field matrices needed to
construct the OBE potentials for these systems.

Following the conventions of Refs.~\cite{Yan:1992gz,Casalbuoni:1996pg,Casalbuoni:1992gi},
we write the heavy-baryon field matrices as
\begin{align}\label{field-HB}
B_{\bar{3}} &=
\begin{pmatrix}
0 & \Lambda_{Q} & \Xi_{Q}^{+1/2} \\
-\Lambda_{Q} & 0 & \Xi_{Q}^{-1/2} \\
-\Xi_{Q}^{+1/2} & -\Xi_{Q}^{-1/2} & 0
\end{pmatrix},\nonumber\\[1mm]
B_{6} &=
\begin{pmatrix}
\Sigma_{Q}^{+1} & \frac{1}{\sqrt{2}}\Sigma_{Q}^{0} & \frac{1}{\sqrt{2}}\Xi_{Q}^{'+1/2} \\
\frac{1}{\sqrt{2}}\Sigma_{Q}^{0} & \Sigma_{Q}^{-1} & \frac{1}{\sqrt{2}}\Xi_{Q}^{'-1/2} \\
\frac{1}{\sqrt{2}}\Xi_{Q}^{'+1/2} & \frac{1}{\sqrt{2}}\Xi_{Q}^{'-1/2} & \Omega_{Q}
\end{pmatrix},\nonumber\\[1mm]
B_{6}^{*} &=
\begin{pmatrix}
\Sigma_{Q}^{*+1} & \frac{1}{\sqrt{2}}\Sigma_{Q}^{*0} & \frac{1}{\sqrt{2}}\Xi_{Q}^{*'+1/2} \\
\frac{1}{\sqrt{2}}\Sigma_{Q}^{*0} & \Sigma_{Q}^{*-1} & \frac{1}{\sqrt{2}}\Xi_{Q}^{*'-1/2} \\
\frac{1}{\sqrt{2}}\Xi_{Q}^{*'+1/2} & \frac{1}{\sqrt{2}}\Xi_{Q}^{*'-1/2} & \Omega_{Q}^{*}
\end{pmatrix}.
\end{align}
%%%\begingroup\setlength{\abovedisplayskip}{2pt}\setlength{\belowdisplayskip}{2pt}\setlength{\jot}{1pt}
\begin{align}
\mathcal{M} &=
\begin{pmatrix}
\frac{\pi^0}{\sqrt{2}}+\frac{\eta}{\sqrt{6}} 
& \pi^+ 
& K^+ \\
\pi^- 
& -\frac{\pi^0}{\sqrt{2}}+\frac{\eta}{\sqrt{6}} 
& K^0 \\
K^- 
& \bar{K}^0 
& -\sqrt{\frac{2}{3}}\,\eta
\end{pmatrix},
\notag\\[1mm]
\mathbb{V} &=
\begin{pmatrix}
\frac{\rho^0}{\sqrt{2}}+\frac{\omega}{\sqrt{2}} 
& \rho^+ 
& K^{*+} \\
\rho^- 
& -\frac{\rho^0}{\sqrt{2}}+\frac{\omega}{\sqrt{2}} 
& K^{*0} \\
K^{*-} 
& \bar{K}^{*0} 
& \phi
\end{pmatrix}.
\label{eq:meson_matrices}
\end{align}

%%%\endgroup

Here $\mathbb{V}_\mu$ denotes the vector-meson matrix
with its Lorentz index made explicit. The normalized
vector-meson field entering the effective Lagrangians is
defined as
\begin{equation*}
V_\mu=\frac{ig_V}{\sqrt{2}}\mathbb{V}_\mu,
\end{equation*}
where $g_V$ is the vector-meson coupling constant.

In the heavy-baryon representation, following
Refs.~\cite{Liu:2011xc,Cheng:2022vgy}, we organize the
effective Lagrangian into the antitriplet, sextet,
and transition sectors.
The kinetic, scalar-meson, vector-meson, and axial-current
contributions are grouped according to their interaction
structures:
\begin{align}
\mathcal{L}_{B}
&=
\mathcal{L}_{B_{\bar{3}}}
+\mathcal{L}_{S}
+\mathcal{L}_{\mathrm{int}},
\label{eq:lag-hb-total}\\[1mm]
\mathcal{L}_{B_{\bar{3}}}
&=
\frac{1}{2}
\left\langle
\bar{B}_{\bar{3}}(iv\cdot D)B_{\bar{3}}
\right\rangle
\nonumber\\
&\quad
+l_B
\left\langle
\bar{B}_{\bar{3}}\sigma B_{\bar{3}}
\right\rangle
\nonumber\\
&\quad
+i\beta_B
\left\langle
\bar{B}_{\bar{3}}v^\mu
(\Gamma_\mu-V_\mu)B_{\bar{3}}
\right\rangle,
\label{eq:lag-hb-B3}\\[1mm]
\mathcal{L}_{S}
&=
-\left\langle
\bar{S}^\alpha
(iv\cdot D-\Delta_B)S_\alpha
\right\rangle
\nonumber\\
&\quad
+l_S
\left\langle
\bar{S}_{\mu}\sigma S^{\mu}
\right\rangle
\nonumber\\
&\quad
+i\beta_S
\left\langle
\bar{S}_{\mu}v_\alpha
(\Gamma^\alpha-V^\alpha)S^{\mu}
\right\rangle
\nonumber\\
&\quad
+\lambda_S
\left\langle
\bar{S}_{\mu}F^{\mu\nu}S_{\nu}
\right\rangle
\nonumber\\
&\quad
+\frac{3ig_1}{2}
v_{\kappa}\epsilon^{\mu\nu\lambda\kappa}
\left\langle
\bar{S}_{\mu}\mathbb{A}_{\nu}S_{\lambda}
\right\rangle,
\label{eq:lag-hb-S}\\[1mm]
\mathcal{L}_{\mathrm{int}}
&=
g_4
\left\langle
\bar{S}^{\mu}\mathbb{A}_{\mu}B_{\bar{3}}
\right\rangle
\nonumber\\
&\quad
+i\lambda_I
\epsilon^{\mu\nu\lambda\kappa}v_\mu
\left\langle
\bar{S}_{\nu}F^{\lambda\kappa}B_{\bar{3}}
\right\rangle
+\mathrm{h.c.}\, ,
\label{eq:lag-hb-int}
\end{align}

where the heavy-baryon sextet field $S^\mu$ is defined by
\begin{equation} \label{eq:Smu} S_{\mu}=B_{\mu}^{*}-\frac{1}{\sqrt{3}}(\gamma_{\mu}+v_{\mu})\gamma^{5}B_{6}. \end{equation}

For the light-meson sector, it is convenient to introduce
the combinations
$L_\mu=\xi^\dagger(\partial_\mu\xi)$ and
$R_\mu=(\partial_\mu\xi)\xi^\dagger$.
The axial current, chiral connection, and vector-field
strength tensor are then expressed as
\begin{align}
\mathbb{A}_\mu
&=\frac{i}{2}(L_\mu+R_\mu),
\nonumber\\
\Gamma_\mu
&=\frac{1}{2}(L_\mu-R_\mu),
\nonumber\\
F_{\mu\nu}
&=
[V_\mu,V_\nu]
+\partial_\mu V_\nu
-\partial_\nu V_\mu \, .
\label{eq:A-Gamma-F}
\end{align}

where the chiral field $\xi$ is defined in terms of the
pseudoscalar-meson matrix $\mathcal{M}$ as
\begin{equation}
\label{eq:xi}
\xi=\exp\left(\frac{i\mathcal{M}}{f_\pi}\right),
\end{equation}
with the pion decay constant $f_\pi=132~\mathrm{MeV}$.

Following the conventions of Ref.~\cite{Cheng:2022vgy}, we first
construct the corresponding scattering amplitudes from the effective
Lagrangians in Eqs.~\eqref{eq:lag-hb-B3}-\eqref{eq:lag-hb-int}.
From these amplitudes, we obtain the effective OBE potentials in
momentum space using the Breit approximation. To model the finite size
of the hadrons and suppress high-momentum contributions, we introduce
a monopole form factor at each interaction
vertex~\cite{Machleidt:1987hj,Machleidt:2000ge,Yamaguchi:2019vea,Cheng:2022vgy}:
\begin{equation}
\mathcal{F}(Q)
=
\frac{\Lambda^2-m_{\mathrm{ex}}^2}
{\Lambda^2-Q^2}.
\label{eq:monopole_form_factor}
\end{equation}
where $\Lambda$ is the cutoff parameter that controls the high-momentum
behavior of the form factor, and $m_{\mathrm{ex}}$ and $Q$ denote the
mass and four-momentum of the exchanged meson, respectively. Applying a Fourier transform to the momentum-space OBE
potential yields the effective interaction potential in
coordinate space~\cite{Machleidt:1987hj,Cheng:2022vgy,Liu:2011xc}:
\begin{equation}
V_{r}
=
\frac{1}{(2\pi)^3}
\int d^3\boldsymbol{Q}\,
e^{-i\boldsymbol{Q}\cdot\boldsymbol{r}}\,
V(\boldsymbol{Q})\,
\mathcal{F}^2(Q).
\label{eq:fourier_potential}
\end{equation}

In the channel basis $(\Lambda_b\Sigma_b,\,\Lambda_b\Sigma_b^{*},\,
\Sigma_b\Sigma_b)$, the coupled-channel potential matrix takes the form
\begin{align}
V
&=
\begin{pmatrix}
V^{11} & V^{12} & V^{13} \\
V^{21} & V^{22} & V^{23} \\
V^{31} & V^{32} & V^{33}
\end{pmatrix}
\notag
\\[1.0em]
&=
\begin{pmatrix}
V^{\Lambda_b\Sigma_b\to\Lambda_b\Sigma_b}
& V^{\Lambda_b\Sigma_b\to\Lambda_b\Sigma_b^*}
& V^{\Lambda_b\Sigma_b\to\Sigma_b\Sigma_b} \\
V^{\Lambda_b\Sigma_b^*\to\Lambda_b\Sigma_b}
& V^{\Lambda_b\Sigma_b^*\to\Lambda_b\Sigma_b^*}
& V^{\Lambda_b\Sigma_b^*\to\Sigma_b\Sigma_b} \\
V^{\Sigma_b\Sigma_b\to\Lambda_b\Sigma_b}
& V^{\Sigma_b\Sigma_b\to\Lambda_b\Sigma_b^*}
& V^{\Sigma_b\Sigma_b\to\Sigma_b\Sigma_b}
\end{pmatrix}.
\label{eq:Vmatrix}
\end{align}
where the diagonal element $V^{ii}$ describes the interaction within
channel $i$, and the off-diagonal element $V^{ij}$ ($i\ne j$) describes
the coupling between channels $i$ and $j$. We give explicit expressions
for these matrix elements below.

Following the OBE interaction structures of
Refs.~\cite{Cheng:2022vgy,Liu:2011xc,Li:2012bt,Lee:2011rka},
we organize the potential matrix in terms of common
radial and spin-dependent kernels.

For an exchanged meson $x$, we introduce the radial
function $D_x=Y_0(\Lambda_x,q_0,m_x,r)$.
The spin-dependent operators are defined by
\begin{align*}
S(\boldsymbol a,\boldsymbol b)
&=\boldsymbol a\cdot\boldsymbol b,\\
T(\boldsymbol a,\boldsymbol b)
&=3(\boldsymbol a\cdot\hat{\boldsymbol r})
(\boldsymbol b\cdot\hat{\boldsymbol r})
-\boldsymbol a\cdot\boldsymbol b,
\end{align*}
where $\hat{\boldsymbol r}=\boldsymbol r/r$.
Here $\boldsymbol{\sigma}$ and $\boldsymbol S_t$
denote the Pauli spin and spin-transition operators,
respectively.

For each channel pair $(i,j)$, we define
\begin{align*}
Y_{ij}^{x}
&=Y_3(\Lambda_x,q_{ij},m_x,r),\\
H_{ij}^{x}
&=H_3(\Lambda_x,q_{ij},m_x,r),\\
\mathcal P_{ij}^{x}
&=S(\boldsymbol a_{ij},\boldsymbol b_{ij})Y_{ij}^{x}\\
&\quad+
T(\boldsymbol a_{ij},\boldsymbol b_{ij})H_{ij}^{x},\\
\mathcal M_{ij}^{x}
&=2S(\boldsymbol a_{ij},\boldsymbol b_{ij})Y_{ij}^{x}\\
&\quad-
T(\boldsymbol a_{ij},\boldsymbol b_{ij})H_{ij}^{x}.
\end{align*}
The energy-transfer parameter $q_{ij}$ is assigned
according to the corresponding exchange process.
The spin-operator pairs are
\begin{align*}
(\boldsymbol a_{11},\boldsymbol b_{11})
&=(\boldsymbol{\sigma}_1,\boldsymbol{\sigma}_2),\\
(\boldsymbol a_{22},\boldsymbol b_{22})
&=(\boldsymbol S_{t3}^{\dagger},\boldsymbol S_{t2}),\\
(\boldsymbol a_{33},\boldsymbol b_{33})
&=(\boldsymbol{\sigma}_1,\boldsymbol{\sigma}_2),\\
(\boldsymbol a_{12},\boldsymbol b_{12})
&=(\boldsymbol S_{t3}^{\dagger},\boldsymbol{\sigma}_2),\\
(\boldsymbol a_{13},\boldsymbol b_{13})
&=(\boldsymbol{\sigma}_1,\boldsymbol{\sigma}_2),\\
(\boldsymbol a_{23},\boldsymbol b_{23})
&=(\boldsymbol{\sigma}_1,\boldsymbol S_{t2}).
\end{align*}

For the isospin-dependent factors, we use
\begin{align*}
\mathcal I_a
&=\boldsymbol{\epsilon}_3^\dagger
\cdot\boldsymbol{\epsilon}_2,\\
\mathcal I_b
&=\boldsymbol{\epsilon}_3^\dagger
\cdot\boldsymbol I_2,\\
\mathcal I_c
&=\boldsymbol I_1\cdot\boldsymbol I_2.
\end{align*}
Here $\boldsymbol{\epsilon}$ denotes the isospin
polarization vector and $\boldsymbol I$ denotes
the isospin operator.

Using the channel ordering of Eq.~\eqref{eq:Vmatrix},
the diagonal and transition potentials in the
double-bottom sector can be expressed as follows:

\begingroup
\small
\setlength{\jot}{2pt}
\allowdisplaybreaks
\begin{align}
V^{11}
&=2l_B l_S D_\sigma
-\frac{\beta_B\beta_S g_V^2}{2}D_\omega
\nonumber\\
&\quad-
\mathcal I_a\left[
\frac{g_2^2}{f_\pi^2}\mathcal P_{11}^{\pi}
+\frac{(\lambda_I g_V)^2}{3}
\mathcal M_{11}^{\rho}
\right],
\label{eq:V_LcSc_LcSc}\\[2mm]
V^{22}
&=2l_B l_S D_\sigma
+\frac{\beta_B\beta_S g_V^2}{2}D_\omega
\nonumber\\
&\quad+
\mathcal I_a\left[
2(\lambda_I g_V)^2\mathcal M_{22}^{\rho}
-\frac{g_4^2}{f_\pi^2}\mathcal P_{22}^{\pi}
\right],
\label{eq:V_LcScs_LcScs}\\[2mm]
V^{33}
&=-l_S^2 D_\sigma
+\frac{(\beta_S g_V)^2}{2}D_\omega
\nonumber\\
&\quad+
\frac{g_1^2}{6f_\pi^2}\mathcal P_{33}^{\eta}
-\frac{(\lambda_S g_V)^2}{3}
\mathcal M_{33}^{\omega}
\nonumber\\
&\quad+
\mathcal I_c\left[
\frac{(\beta_Sg_V)^2}{2}D_\rho
+\frac{g_1^2}{2f_\pi^2}\mathcal P_{33}^{\pi}
\right.
\nonumber\\
&\hspace{20mm}\left.
-\frac{(\lambda_S g_V)^2}{3}
\mathcal M_{33}^{\rho}
\right],
\label{eq:V_ScSc_ScSc}\\[2mm]
V^{12}
&=\mathcal I_a\left[
\frac{2(\lambda_I g_V)^2}{\sqrt{3}}
\mathcal M_{12}^{\rho}
-\frac{g_2g_4}{f_\pi^2}
\mathcal P_{12}^{\pi}
\right],
\label{eq:V_LcSc_LcScs}\\[2mm]
V^{13}
&=\mathcal I_b\left[
\frac{g_1g_2}{\sqrt{2}f_\pi^2}
\mathcal P_{13}^{\pi}
\right.
\nonumber\\
&\hspace{20mm}\left.
+\frac{2\lambda_I\lambda_S g_V^2}{3\sqrt{6}}
\mathcal M_{13}^{\rho}
\right],
\label{eq:V_LcSc_ScSc}\\[2mm]
V^{23}
&=\mathcal I_b\left[
\frac{g_2g_3}{\sqrt{2}f_\pi^2}
\mathcal P_{23}^{\pi}
\right.
\nonumber\\
&\hspace{20mm}\left.
-\frac{\lambda_I\lambda_S g_V^2}{3\sqrt{2}}
\mathcal M_{23}^{\rho}
\right].
\label{eq:V_LcScs_ScSc}
\end{align}
\endgroup

The radial dependence of the OBE interaction is
specified by the Yukawa function and its tensor
counterpart,
\begin{align*}
Y(x)&=\frac{e^{-x}}{x},\\
H(x)&=\left(1+\frac{3}{x}
+\frac{3}{x^2}\right)Y(x).
\end{align*}
Starting from the monopole-regularized radial functions
of Refs.~\cite{Cheng:2022vgy,Liu:2011xc},
we collect the common exponential terms and express
the coordinate-space kernels in the equivalent form
\begin{align}
Y_0(\Lambda,q_0,m,r)
&=\frac{1}{4\pi}
\left[
\frac{e^{-ur}-e^{-\chi r}}{r}
\right.
\nonumber\\
&\hspace{15mm}\left.
-\frac{\beta^2}{2\chi}e^{-\chi r}
\right],
\nonumber\\[1mm]
Y_3(\Lambda,q_0,m,r)
&=\frac{1}{12\pi}
\left[
u^2\frac{e^{-ur}-e^{-\chi r}}{r}
\right.
\nonumber\\
&\hspace{15mm}\left.
-\frac{\beta^2\chi}{2}e^{-\chi r}
\right],
\nonumber\\[1mm]
H_3(\Lambda,q_0,m,r)
&=\frac{1}{12\pi}
\bigg\{
u^3H(ur)-\chi^3H(\chi r)
\nonumber\\
&\hspace{10mm}
-\frac{\beta^2\chi}{2}
\left[Y(\chi r)+e^{-\chi r}\right]
\bigg\},
\label{eq:YZH}
\end{align}
where 
\begin{align}
u
&=
\text{Sign}
\left[
\text{Re}
\left(
e^{i\theta}\sqrt{m^2-q_0^2}
\right)
\right]
\sqrt{m^2-q_0^2},
\notag\\
\beta
&=
\sqrt{\Lambda^2-m^2},
\notag\\
\chi
&=
\sqrt{\Lambda^2-q_0^2}.
\label{eq:u-beta-chi}
\end{align}

%%%The matrix elements take the following values:
The matrix elements are listed in Tab.~\ref{tab:spin-matrix-elements} and Tab.~\ref{tab:isospin_matrix_elements}.

\begin{table*}[htbp]
\centering
\caption{\label{tab:spin-matrix-elements}
Spin-dependent matrix elements in the coupled
${}^3S_1$--${}^3D_1$ basis. The additional matrix element in the
${}^1S_0$ basis is also listed.
}
\renewcommand{\arraystretch}{1.1}
\setlength{\tabcolsep}{0.04cm}
%%%\tiny
%%%\resizebox{\linewidth}{!}{
\begin{tabular}{@{}cccc@{}}
\hline
\hline
$\mathcal{O}$
&
$\begin{pmatrix}
\langle {}^3S_1|\mathcal{O}|{}^3S_1\rangle &
\langle {}^3S_1|\mathcal{O}|{}^3D_1\rangle\\
\langle {}^3D_1|\mathcal{O}|{}^3S_1\rangle &
\langle {}^3D_1|\mathcal{O}|{}^3D_1\rangle
\end{pmatrix}$
&
$\mathcal{O}$
&
$\begin{pmatrix}
\langle {}^3S_1|\mathcal{O}|{}^3S_1\rangle &
\langle {}^3S_1|\mathcal{O}|{}^3D_1\rangle\\
\langle {}^3D_1|\mathcal{O}|{}^3S_1\rangle &
\langle {}^3D_1|\mathcal{O}|{}^3D_1\rangle
\end{pmatrix}$
\\
\hline
$S(\boldsymbol{\sigma}_1,\boldsymbol{\sigma}_2)$
&
$\begin{pmatrix}
1 & 0\\
0 & 1
\end{pmatrix}$
&
$T(\boldsymbol{\sigma}_1,\boldsymbol{\sigma}_2)$
&
$\begin{pmatrix}
0 & 2\sqrt{2}\\
2\sqrt{2} & -2
\end{pmatrix}$
\\

$S(\boldsymbol{S}_{t3}^{\dagger},\boldsymbol{S}_{t2})$
&
$\begin{pmatrix}
\frac{1}{3} & 0\\
0 & \frac{1}{3}
\end{pmatrix}$
&
$T(\boldsymbol{S}_{t3}^{\dagger},\boldsymbol{S}_{t2})$
&
$\begin{pmatrix}
0 & -\frac{5}{3\sqrt{2}}\\
-\frac{5}{3\sqrt{2}} & \frac{5}{6}
\end{pmatrix}$
\\

$S(\boldsymbol{S}_{t3}^{\dagger},\boldsymbol{\sigma}_2)$
&
$\begin{pmatrix}
-2\sqrt{\frac{2}{3}} & 0\\
0 & -2\sqrt{\frac{2}{3}}
\end{pmatrix}$
&
$T(\boldsymbol{S}_{t3}^{\dagger},\boldsymbol{\sigma}_2)$
&
$\begin{pmatrix}
0 & \frac{1}{\sqrt{3}}\\
\frac{1}{\sqrt{3}} & -\frac{1}{\sqrt{6}}
\end{pmatrix}$
\\

$S(\boldsymbol{\sigma}_1,\boldsymbol{S}_{t2})$
&
$\begin{pmatrix}
2\sqrt{\frac{2}{3}} & 0\\
0 & 2\sqrt{\frac{2}{3}}
\end{pmatrix}$
&
$T(\boldsymbol{\sigma}_1,\boldsymbol{S}_{t2})$
&
$\begin{pmatrix}
0 & -\frac{1}{\sqrt{3}}\\
-\frac{1}{\sqrt{3}} & \frac{1}{\sqrt{6}}
\end{pmatrix}$
\\
\hline
\multicolumn{4}{c}{
$\langle {}^1S_0|
S(\boldsymbol{\sigma}_1,\boldsymbol{\sigma}_2)
|{}^1S_0\rangle=-3$
}
\\
\hline
\hline
\end{tabular}
%%%}
\end{table*}

\begin{table}[htbp]
\centering
\caption{\label{tab:isospin_matrix_elements}
Matrix elements of the isospin-dependent operators for $I=1$.
}
\renewcommand{\arraystretch}{1.1}
\setlength{\tabcolsep}{0.12cm}
%%%\footnotesize
\begin{tabular}{cc}
\hline
\hline
~~Operator ~~~&~~~ Matrix element~~ \\
\hline
$\boldsymbol{\epsilon}_3^\dagger\cdot\boldsymbol{\epsilon}_2$
& $1$ \\
$\boldsymbol{\epsilon}_3^\dagger\cdot\boldsymbol{I}_2$
& $-\sqrt{2}$ \\
$\boldsymbol{I}_1\cdot\boldsymbol{I}_2$
& $-1$ \\
\hline
\hline
\end{tabular}
\end{table}

In our numerical calculations, we use the pion
decay constant $f_\pi=132~\mathrm{MeV}$ in the
field normalization convention of
Ref.~\cite{Cheng:2022vgy}.
For the heavy-baryon interaction vertices, we adopt
the coupling constants and symmetry relations given
in Eq.~(31) of Ref.~\cite{Liu:2011xc} and extend
them to the bottom sector using heavy-quark
flavor symmetry:

\begin{equation*}
\begin{aligned}
g_2 &= -0.598,
& g_4 &= 0.999,
& g_1 &= \frac{\sqrt{8}}{3}g_4, \\
g_3 &= \sqrt{\frac{2}{3}}g_4,
& g_5 &= -\sqrt{2}g_4,
& g_A &= 1.25, \\
l_B &= -3.1,
& l_S &= -2l_B,
& \beta_B g_V &= -6.0, \\
\beta_S g_V \!\! &=\! -2\beta_B g_V,
& \lambda_S g_V \!\! &=\! 19.2\,\mathrm{GeV}^{-1},
& \lambda_I g_V \!\! &=\! -\frac{\lambda_S g_V}{\sqrt{8}} .
\end{aligned}
\end{equation*}

Using the effective coordinate-space potential $V_r$ between the
constituent hadrons, we expand the two-body wave function with the
Gaussian expansion method
(GEM)~\cite{Hiyama:2018ivm,Myo:2014ypa,Balslev:1971vb,Mizusaki:2014pxa,Cheng:2022vgy}
and solve the coupled-channel Schr\"odinger equation in the resulting
basis. This yields the energy eigenvalues and corresponding eigenfunctions
of the double-bottom six-quark molecular systems. We then apply the
complex scaling method (CSM) to treat bound states below threshold and
near-threshold resonance poles within the same numerical framework.
For a suitable range of scaling angles, the complex-scaled resonance
wave functions are square-integrable and can therefore be determined
numerically by expanding them in the Gaussian basis.

\subsection{The Gaussian expansion method and complex scaling method}
With the coordinate-space effective potentials for the coupled channels
in hand, we combine the Gaussian expansion method (GEM) with the complex
scaling method (CSM) to solve the coupled-channel Schr\"odinger equation.
This approach treats subthreshold bound states and near-threshold
resonances within a single numerical framework. Resonances correspond
to poles of the scattering matrix in the complex energy plane, and the
associated complex eigenenergies can be written as
\begin{equation}
E=E_R-i\frac{\Gamma}{2},
\label{eq:complex-energy}
\end{equation}
where $E_R=\operatorname{Re}(E)$ is the real part of the complex pole
energy and $\Gamma=-2\operatorname{Im}(E)$ is the corresponding decay
width. Depending on the choice of energy zero, $E_R$ gives either the
pole mass or the pole energy relative to the threshold.

In the CSM, the operator $U(\theta)$ transforms the
relative coordinate $\bm{r}$ and its conjugate momentum $\bm{p}$ as
follows: 
\begin{equation}
\bm r \rightarrow \bm r e^{i\theta},\qquad
\bm p \rightarrow \bm p e^{-i\theta},
\label{eq:csm-transform}
\end{equation}
where $\theta$ is the real-valued complex scaling angle. Under this
transformation, the original Hamiltonian $H$ becomes
\begin{equation}
H^\theta=U(\theta)HU^{-1}(\theta),
\end{equation}
The corresponding complex-scaled wave function $\Psi^\theta$ and
eigenenergy $E^\theta$ satisfy the Schr\"odinger equation
\begin{equation}
H^\theta\Psi^\theta=E^\theta\Psi^\theta .
\label{eq:csm-schrodinger}
\end{equation}

In the CSM, each continuum branch rotates about its channel threshold
into the lower half of the complex energy plane as the complex scaling
angle $\theta$ increases. The bound-state energies and the positions of
physical resonance poles remain relatively stable over a suitable range
of $\theta$. The stability of a pole position as $\theta$ varies thus
provides an important criterion for distinguishing physical resonances
from discretized continuum states.

For the coupled-channel system considered here, the complex-scaled
radial Schr\"odinger equation takes the form
\begin{equation}
\begin{aligned}
&
\left[
\frac{e^{-2i\theta}}{2\mu_j}
\left(
-\frac{d^2}{dr^2}
+
\frac{l_j(l_j+1)}{r^2}
\right)
+
W_j
\right]\psi_j^\theta(r)
\\
&\quad
+
\sum_k
V_{jk}\left(r e^{i\theta}\right)
\psi_k^\theta(r)
=
E^\theta\psi_j^\theta(r) \,,
\end{aligned}
\label{eq:coupled-csm}
\end{equation}
where $j$ and $k$ label the coupled channels, $\mu_j$ and $l_j$ are the
reduced mass and orbital angular momentum of channel $j$, respectively,
and $W_j$ is the energy term associated with its threshold. The function
$\psi_j^\theta(r)=rR_j^\theta(r)$ is the complex-scaled reduced radial
wave function in channel $j$, where $R_j^\theta(r)$ denotes the
corresponding radial wave function. The quantity $E^\theta$ is the
corresponding complex eigenenergy. The matrix
element $V_{jk}$ gives the effective interaction between channels $j$ and
$k$ in the OBE model. When the lowest threshold is chosen as the energy
zero, $W_j$ is the difference between the threshold energy of channel $j$
and the lowest threshold energy. When the energy is expressed as the
total mass, $W_j$ is the two-body threshold mass of channel $j$.

In the numerical calculation, we expand the radial wave function
$R_j^\theta(r)$ in each channel in a Gaussian basis.
For channel $j$ with orbital angular momentum $l_j$,
the expansion reads
\begin{equation}
R_j^\theta(r)
=
\sum_{n=1}^{n_{\max}}
C_{jn}^{\theta}\,
\phi_{nl_j}(r) \,,
\label{eq:gem-expansion}
\end{equation}
where $C_{jn}^{\theta}$ is the expansion coefficient of the $n$th Gaussian
basis function in channel $j$, and $\phi_{nl}(r)$ is the Gaussian basis
function with orbital angular momentum $l$. Its explicit form is
\begin{equation}
\phi_{nl}(r)
=
N_{nl}\,r^l\exp(-\nu_n r^2) \,,
\label{eq:gaussian-basis}
\end{equation}
where $N_{nl}$ is the normalization factor and $\nu_n$ controls the
radial width of the $n$th Gaussian basis function. To describe both
the short-range region dominated by the OBE potential and the
large-distance tails of the wave functions of loosely bound
near-threshold molecular states, we choose the radial scales $r_n$
to form the following geometric progression:
\begin{equation}
r_n=r_{\min}a^{n-1},\quad
a=\left(\frac{r_{\max}}{r_{\min}}\right)^{1/(n_{\max}-1)},
\quad
\nu_n=\frac{1}{r_n^2},
\label{eq:gaussian-range}
\end{equation}
where $a$ is the common ratio between successive radial scales, and the
Gaussian width parameter $\nu_n$ is determined by the corresponding
radial scale $r_n$. In our numerical calculations, we use the following
basis parameters:
\begin{equation}
n_{\max}=25,\qquad
r_{\min}=0.2~{\rm fm},\qquad
r_{\max}=25~{\rm fm}.
\label{eq:gem-parameters}
\end{equation}
With these parameters, the Gaussian basis spans a broad range of radial
distances. It thus describes both the region where the OBE potential is
appreciable and the long-range tails of the wave functions of loosely
bound near-threshold molecular states.

Using the relation $\psi_j^\theta(r)=rR_j^\theta(r)$ and
substituting the expansion in Eq.~\eqref{eq:gem-expansion}
into the complex-scaled coupled-channel Schr\"odinger equation,
we reduce the coupled differential equations to a generalized
matrix eigenvalue problem.
Solving this generalized eigenvalue problem for the complex-symmetric
Hamiltonian matrix yields the bound-state and resonance energies together
with the discretized continuum eigenvalues along branches that rotate
as the complex scaling angle $\theta$ varies, all within the same
numerical framework. At a given cutoff parameter $\Lambda$, we solve the
generalized eigenvalue problem at different complex scaling
angles. Candidate bound-state and resonance poles are identified
as isolated eigenvalues that remain approximately stationary
as $\theta$ varies, in contrast to the rotating continuum
eigenvalues. For illustration, we select representative
complex energy spectra in which the rotation of the continuum
and the stability of isolated poles can be clearly resolved
at $\theta=20^\circ$, $25^\circ$, and $30^\circ$.

For bound states, we use the usual normalization of the wave
function to define the channel probabilities and the
root-mean-square radius. For resonances in the CSM, the
complex-scaled wave functions are square-integrable, and their
generalized matrix elements can be defined using the
$c$-product~\cite{Cheng:2022vgy}.

In the nonorthogonal Gaussian basis, the generalized channel
component is defined as
\begin{equation}
P_j
=
\frac{
(C_j^\theta)^T\mathsf{N}_j C_j^\theta
}{
\displaystyle\sum_k
(C_k^\theta)^T\mathsf{N}_k C_k^\theta
},
\qquad
\sum_j P_j=1,
\label{eq:c-product-prob}
\end{equation}
where $C_j^\theta$ denotes the vector of Gaussian expansion
coefficients in channel $j$, $\mathsf{N}_j$ is the corresponding
overlap matrix, and the superscript $T$ denotes the transpose
without complex conjugation.

To characterize the relative contributions of the different
channels, we also define the normalized real-valued weights
\begin{equation}
w_j^\theta
=
\frac{
(C_j^\theta)^\dagger\mathsf{N}_j C_j^\theta
}{
\displaystyle\sum_k
(C_k^\theta)^\dagger\mathsf{N}_k C_k^\theta
},
\qquad
\sum_j w_j^\theta=1,
\label{eq:channel-weights}
\end{equation}
where the superscript $\dagger$ denotes the Hermitian
conjugate. The relative channel contributions reported
in the numerical tables for resonances are given by
$100w_j^\theta$. These weights are used to characterize
the channel composition of the complex-scaled eigenvectors
and should not be interpreted as ordinary resonance
probabilities.

Under the complex scaling transformation, the squared
relative-distance operator transforms as
\begin{equation}
U(\theta)r^2U^{-1}(\theta)=r^2e^{2i\theta}.
\label{eq:scaled-radius-operator}
\end{equation}
Following Ref.~\cite{Cheng:2022vgy}, the generalized
root-mean-square radius in the $c$-product formalism
is defined as
\begin{equation}
r_{\mathrm{RMS}}
=
\sqrt{
\frac{
\left\langle
\Psi^\theta
\middle|
r^2e^{2i\theta}
\middle|
\Psi^\theta
\right\rangle_c
}{
\left\langle
\Psi^\theta
\middle|
\Psi^\theta
\right\rangle_c
}
}.
\label{eq:rms-csm}
\end{equation}

For resonances, the complex root-mean-square radii
reported in our numerical tables are evaluated using
the ordinary Hermitian inner product as follows:
\begin{equation}
\widetilde{r}_{\mathrm{RMS}}^\theta
=
\sqrt{
\frac{
\left\langle
\Psi^\theta
\middle|
r^2e^{2i\theta}
\middle|
\Psi^\theta
\right\rangle
}{
\left\langle
\Psi^\theta
\middle|
\Psi^\theta
\right\rangle
}
}.
\label{eq:radius-indicator}
\end{equation}
Since the expectation value of $r^2$ evaluated with the
ordinary Hermitian inner product is real and nonnegative,
Eq.~\eqref{eq:radius-indicator} can be rewritten as
\begin{equation}
\widetilde{r}_{\mathrm{RMS}}^\theta
=
e^{i\theta}\rho_\theta,
\qquad
\rho_\theta=
\sqrt{
\frac{
\langle\Psi^\theta|r^2|\Psi^\theta\rangle
}{
\langle\Psi^\theta|\Psi^\theta\rangle
}
}.
\label{eq:radius-phase}
\end{equation}
Consequently, the ratio of its imaginary part to its
real part is
\begin{equation}
\frac{
\operatorname{Im}\widetilde{r}_{\mathrm{RMS}}^\theta
}{
\operatorname{Re}\widetilde{r}_{\mathrm{RMS}}^\theta
}
=\tan\theta.
\label{eq:radius-phase-ratio}
\end{equation}
This quantity is generally dependent on the complex
scaling angle and serves as an auxiliary measure of
the complex-scaled wave function rather than an
angle-independent physical radius of the resonance.

For resonances, both the generalized channel components and
the generalized root-mean-square radius can be complex.
The real-valued percentages reported in the numerical tables
should be distinguished from the complex channel components
defined in Eq.~\eqref{eq:c-product-prob}.
The interpretation of these percentages and the tabulated
complex radii depends on the normalization and postprocessing
prescriptions used for the complex-scaled eigenvectors.
They should therefore not be identified directly with ordinary
channel probabilities or the spatial extent of a stable
bound state.

\section{Results and discussions}
\label{sec:result}
Using the theoretical framework and numerical methods described in
Sec.~II, we study both the double-bottom baryon-baryon sector and the
hidden-bottom baryon-antibaryon sector. In the double-bottom sector,
we couple the $\Lambda_b\Sigma_b$, $\Lambda_b\Sigma_b^{*}$, and
$\Sigma_b\Sigma_b$ channels with $I(J^P)=1(1^{+})$. In the hidden-bottom
sector, we couple the $\Lambda_b\bar{\Sigma}_b$,
$\Lambda_b\bar{\Sigma}_b^{*}$, and $\Sigma_b\bar{\Sigma}_b$ channels
with $I^G(J^{PC})=1^{+}(1^{--})$. The cutoff $\Lambda$ is the principal
phenomenological input of the one-boson-exchange (OBE) model and
reflects the effective spatial extent of the constituent baryons.
Guided by values suggested for other coupled baryon-baryon systems,
we use $0.8$-$1.1~\mathrm{GeV}$ as a reference range for natural
values of $\Lambda$.

Following the threshold-based analysis of Ref.~\cite{Cheng:2022vgy},
we examine the pole positions relative to the corresponding
two-body thresholds. For a bound state, we define the binding
energy as
\begin{equation}
B=M_{\mathrm{th}}-E,
\label{eq:binding-energy}
\end{equation}
where $M_{\mathrm{th}}$ denotes the lowest two-body threshold
of the system and $E$ is the bound-state mass. A positive
binding energy indicates that the pole lies below the lowest
two-body threshold.

For bound states, we focus on shallow, spatially extended solutions
obtained at cutoff values within or close to this natural range.
We exclude solutions with a root-mean-square radius
$r_{\mathrm{RMS}}<1~\mathrm{fm}$ from our discussion of loosely bound
molecular candidates. The OBE model is best suited to systems governed
by residual strong interactions at intermediate and long distances.
Its description of compact, deeply bound configurations dominated by
quark degrees of freedom is less reliable.

For near-threshold resonances, we examine the pole positions relative
to the channel thresholds, their stability as the complex scaling angle
$\theta$ varies, and the corresponding widths and channel compositions.

The complex-scaled energy spectra and the numerical tables
serve complementary purposes in our analysis.
The representative complex-scaled spectra illustrate
the rotation of the continuum and the identification of
isolated eigenvalues that remain approximately stationary
under changes in the complex scaling angle.
The quantitative properties of the selected molecular
candidates, including pole masses, widths, root-mean-square
radii, and channel compositions, are reported separately
in the numerical tables.
A one-to-one correspondence between the illustrative
isolated poles and the selected pole trajectories is
not established in the present analysis.

The scaling angles $20^\circ$, $25^\circ$, and $30^\circ$
are used to examine the stability of the pole positions.
The complex RMS radii reported in the numerical tables
are evaluated at $\theta=30^\circ$ using
Eq.~\eqref{eq:radius-indicator}.
Their phases are therefore close to $30^\circ$, as
expected from Eq.~\eqref{eq:radius-phase-ratio}.
The identification of resonance candidates relies
primarily on their pole positions, finite two-body
widths, and stability under changes in the complex
scaling angle.

To investigate the dynamics underlying bound-state formation and the
emergence of near-threshold resonance poles, we examine the diagonal
effective potentials as functions of the separation $r$ between the
two hadrons.
Exchange of the $\sigma$ meson provides most of the intermediate-range
attraction. The $\rho$ and $\omega$ exchanges introduce a marked
dependence on spin and isospin at short distances, while the $\pi$ and
$\eta$ exchanges do so at longer distances. Assessing whether a bound
state forms requires considering both the attraction in the diagonal
channels and the coupling between channels.

To relate the hidden-bottom potentials to their double-bottom
counterparts, we apply the $G$-parity transformation to each
light-meson exchange contribution,
\begin{equation}
V_i^{A\bar{B}} = G_i\,V_i^{AB},
\label{eq:g_parity_potential}
\end{equation}
where $A$ and $B$ denote bottom baryons, $V_i$ denotes the potential
due to exchange of meson $i$, and $G_i$ is the $G$-parity eigenvalue
of that meson. As shown in Tab.~\ref{tab:g_parity}, the $\pi$- and
$\omega$-exchange contributions change sign, while the $\eta$-,
$\sigma$-, and $\rho$-exchange contributions retain their signs.

\begin{table}[htbp]
\centering
\caption{\label{tab:g_parity}
$G$-parity eigenvalues of the exchanged light mesons.
}
\renewcommand{\arraystretch}{1.1}
\setlength{\tabcolsep}{0.18cm}
\begin{tabular}{cccccc}
\hline
\hline
~~Meson ~~&~~ $\pi$ ~~&~~ $\eta$ ~~&~~ $\sigma$ ~~&~~ $\rho$ ~~&~~ $\omega$ ~~ \\
\hline
$G_i$ & $-1$ & $+1$ & $+1$ & $+1$ & $-1$ \\
\hline
\hline
\end{tabular}
\end{table}

In both sectors, we treat the interacting baryons and antibaryons as
stable particles within a two-body framework. Three-body effects
associated with the decays $\Sigma_b^{(*)}\to\Lambda_b\pi$ and their
charge conjugates are omitted from the calculation%
~\cite{Hernandez:2011tx,Limphirat:2007iq,Lin:2022wmj,Du:2021zzh}.
The calculated resonance widths should therefore be interpreted as
effective widths generated by coupling to the open two-body channels
included in the model. Determining the total physical widths would
also require accounting for the omitted decay mechanisms.

\subsection{Single-channel double-bottom $\Lambda_b\Sigma_b$ system}
Our numerical scan indicates that the single-channel $\Lambda_b\Sigma_b$
system with $I(J^P)=1(0^{+})$ supports a bound-state candidate below
the two-body threshold of $11432.80~\mathrm{MeV}$.

As shown in Tab.~\ref{tab:bottom-single-channel}, the calculation
yields bound-state solutions for the cutoff values
$\Lambda=0.95$, $1.02$, and $1.10~\mathrm{GeV}$.
The corresponding binding energies are $2.10$, $5.70$, and
$14.10~\mathrm{MeV}$, respectively.
As $\Lambda$ increases, the pole mass decreases from
$11430.70$ to $11418.70~\mathrm{MeV}$, while the
root-mean-square radius $r_{\mathrm{RMS}}$ decreases from
$3.55$ to $1.02~\mathrm{fm}$.
The solution at $\Lambda=0.95~\mathrm{GeV}$ is weakly bound
and spatially extended. The increasing binding energy and
decreasing radius indicate that the state becomes more compact
at larger cutoff values. These results support its interpretation
as a $\Lambda_b\Sigma_b$ molecular candidate within the
present OBE model.

\begin{table}[htbp]
\centering
\caption{\label{tab:bottom-single-channel}
Numerical results for the single-channel double-bottom
$\Lambda_b\Sigma_b$ system with $I(J^P)=1(0^{+})$.
The cutoff parameter $\Lambda$ is given in GeV,
the pole mass $E$ in MeV, and the root-mean-square
radius $r_{\mathrm{RMS}}$ in fm.
The two-body threshold is $11432.80~\mathrm{MeV}$.
$P({}^{1}S_0)$ denotes the probability (in percent)
of the $\Lambda_b\Sigma_b({}^{1}S_0)$ component.
}
\renewcommand{\arraystretch}{1.1}
%%%\scalebox{0.9}{
\begin{tabular}{c|cccc}
\hline
\hline
~~ $I(J^{P})$ ~~~&~~~ $\Lambda$ ~~~&~~~ $E$ ~~~&~~~ $r_{\mathrm{RMS}}$ ~~~&~~~ $P({}^{1}S_0)$ ~~ \\
\hline
\multirow{3}{*}{$1(0^{+})$}
& $0.95$ & $11430.70$ & $3.55$ & $100$ \\
& $1.02$ & $11427.10$ & $1.47$ & $100$ \\
& $1.10$ & $11418.70$ & $1.02$ & $100$ \\
\hline
\hline
\end{tabular}
%%%}
\end{table}

\begin{figure}[htbp]
\centering
\includegraphics[width=\linewidth]{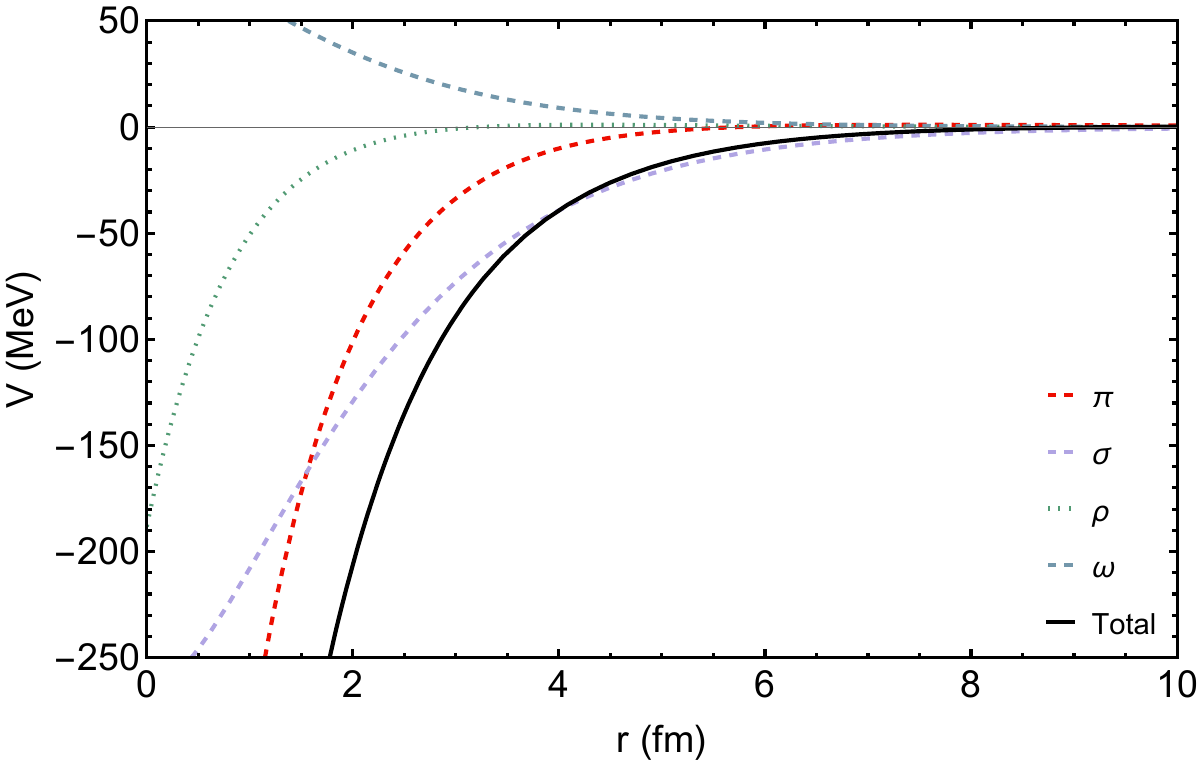}
\vspace{-0.8cm}
\caption{\label{fig:single-channel-potential}
Coordinate-space effective potential for the single-channel
$\Lambda_b\Sigma_b$ system with $I(J^P)=1(0^{+})$ at a cutoff of
$\Lambda=1.00~\mathrm{GeV}$. The curves show the individual contributions
from $\pi$, $\sigma$, $\rho$, and $\omega$ exchange, together with the
total one-boson-exchange (OBE) potential. The horizontal axis shows the
separation $r$ between the two baryons, and the vertical axis shows the
effective potential $V(r)$. The solid horizontal line marks $V(r)=0$.
}
\end{figure}

Fig.~\ref{fig:single-channel-potential} shows that the $\pi$-,
$\sigma$-, and $\rho$-exchange potentials are all negative and hence
attractive in this channel. Pion exchange makes an important contribution
to the long-range attraction, while $\sigma$ exchange provides appreciable
attraction primarily at intermediate distances. The attractive
$\rho$-exchange potential has a shorter range and strengthens the net
attraction mainly at short to intermediate distances. The
$\omega$-exchange potential is positive and thus repulsive, partially
offsetting the attraction. The sum of all four contributions remains
negative throughout the range shown. Attraction therefore dominates in
this channel and favors bound-state formation.

\subsection{Double-bottom six-quark molecular systems}
\begin{figure}[htbp]
\centering
\includegraphics[width=\linewidth]{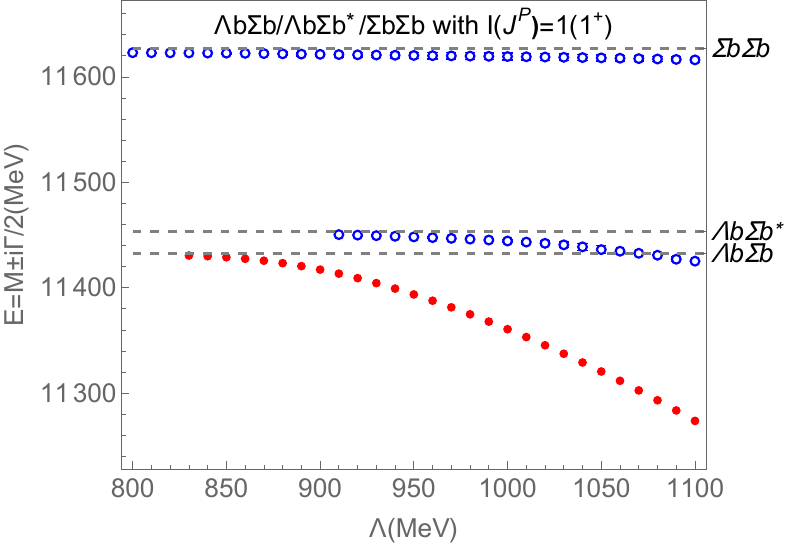}
\vspace{-0.8cm}
\caption{\label{fig:BB-mass}
Pole masses as functions of the cutoff parameter $\Lambda$ for
the coupled $\Lambda_b\Sigma_b$, $\Lambda_b\Sigma_b^{*}$, and
$\Sigma_b\Sigma_b$ channels with $I(J^P)=1(1^{+})$. The three horizontal
dashed lines mark the $\Lambda_b\Sigma_b$, $\Lambda_b\Sigma_b^{*}$,
and $\Sigma_b\Sigma_b$ thresholds. Filled red circles denote bound-state
solutions below the lowest threshold, and open blue circles denote poles
near the higher thresholds. The horizontal axis shows the cutoff
$\Lambda$, and the vertical axis shows the pole mass, both in
$\mathrm{MeV}$.
}
\end{figure}

Fig.~\ref{fig:BB-mass} indicates that the coupled
$\Lambda_b\Sigma_b$, $\Lambda_b\Sigma_b^{*}$, and $\Sigma_b\Sigma_b$
system may support both a bound state below the dominant-channel
threshold and resonance poles near the higher thresholds in the
isovector $I(J^P)=1(1^{+})$ sector.

\begin{table*}[htbp]
\centering

\caption{\label{tab:bottom-coupled-channel}
Numerical results for the coupled $\Lambda_b\Sigma_b$,
$\Lambda_b\Sigma_b^{*}$, and $\Sigma_b\Sigma_b$ channels in the
$I(J^P)=1(1^{+})$ sector of the double-bottom system.
The cutoff parameter $\Lambda$ is given in GeV, the absolute
pole energy $E$ in MeV, and the root-mean-square radius
$r_{\mathrm{RMS}}$ in fm.
The corresponding two-body thresholds are $11432.80$,
$11453.00$, and $11626.80~\mathrm{MeV}$, respectively.
For complex-energy poles, the width is given by
$\Gamma=-2\,\operatorname{Im}(E)$.
The last column lists the channel probabilities for bound
states and the relative channel contributions for resonances,
both expressed in percent and denoted by $W$, in the following order:
$\Lambda_b\Sigma_b({}^{3}S_1)$,
$\Lambda_b\Sigma_b({}^{3}D_1)$,
$\Lambda_b\Sigma_b^{*}({}^{3}S_1)$,
$\Lambda_b\Sigma_b^{*}({}^{3}D_1)$,
$\Sigma_b\Sigma_b({}^{3}S_1)$, and
$\Sigma_b\Sigma_b({}^{3}D_1)$.
The real-valued channel contributions for resonances
should not be interpreted as ordinary probabilities.
For resonances, the tabulated RMS radii are complex and should
not be interpreted directly as the real-valued spatial extent
of stable bound states.
}

%%%\resizebox{\linewidth}{!}{
\begin{tabular}{c|cccc}  
\hline
\hline
~~ $I(J^{P})$& $\Lambda$ & $E$ & $r_{\mathrm{RMS}}$ & $W({}^{3}S_1/{}^{3}D_1/{}^{3}S_1/{}^{3}D_1/{}^{3}S_1/{}^{3}D_1)$ ~~\\
\hline
\multirow{3}{*}{$1(1^{+})$}
& $0.83$
& $11430.60$
& $3.60$
& $90.72/5.63/2.94/0.20/0.27/0.24$ \\
& $0.88$
& $11423.30$
& $1.38$
& $71.95/13.62/8.16/0.69/3.64/1.94$\\
& $0.92$
& $11409.10$
& $1.01$
& $60.75/15.91/8.59/0.81/9.52/4.41$ \\
\hline
\multirow{3}{*}{$1(1^{+})$}
~~~&~~~ $0.91$
~~~&~~~ $11450.40-0.39i$
~~~&~~~ $1.73+1.00i$
~~~& $1.54/2.22/80.56/14.77/0.64/0.27$ \\
& $0.97$
& $11446.80-0.47i$
& $1.27+0.73i$
& $2.26/3.66/72.42/16.18/3.84/1.64$\\
& $1.02$
& $11442.10-1.00i$
& $1.01+0.58i$
& $5.20/6.87/51.68/13.53/15.96/6.76$ \\
\hline
\multirow{3}{*}{$1(1^{+})$}
& $0.80$
& $11622.90-0.24i$
& $3.73+2.15i$
& $0.33/0.19/0.01/0.00/78.30/21.17$ \\
& $0.95$
& $11620.30-1.43i$
& $1.84+1.06i$
& $1.17/0.62/0.04/0.02/70.37/27.78$ \\
& $1.10$
& $11616.10-0.97i$
& $1.43+0.82i$
& $2.24/1.19/0.09/0.03/67.79/28.66$ \\
\hline
\hline
\end{tabular}
%%%}
\end{table*}

Tab.~\ref{tab:bottom-coupled-channel} lists three representative sets
of poles in the isovector $I(J^P)=1(1^{+})$ sector of the coupled
$\Lambda_b\Sigma_b$, $\Lambda_b\Sigma_b^{*}$, and $\Sigma_b\Sigma_b$
system. For the cutoff values $\Lambda=0.83$, $0.88$, and
$0.92~\mathrm{GeV}$, the first set consists of bound-state poles
below the lowest $\Lambda_b\Sigma_b$ threshold of
$11432.80~\mathrm{MeV}$. The corresponding binding energies
are $2.20$, $9.50$, and $23.70~\mathrm{MeV}$, respectively.
As $\Lambda$ increases, the pole mass decreases from
$11430.60$ to $11409.10~\mathrm{MeV}$, while the root-mean-square
radius $r_{\mathrm{RMS}}$ decreases from $3.60$ to
$1.01~\mathrm{fm}$, indicating that the state becomes more compact.

The combined probability of the $\Lambda_b\Sigma_b({}^{3}S_1)$
and $\Lambda_b\Sigma_b({}^{3}D_1)$ components decreases from
$96.35\%$ to $76.66\%$ as the cutoff increases. Nevertheless,
the $\Lambda_b\Sigma_b$ channel remains dominant for all three
representative cutoff values. The increasing $D$-wave contribution
and the larger admixture of the higher-threshold channels indicate
appreciable partial-wave mixing and coupled-channel effects.
The small binding energy and large root-mean-square radius at
$\Lambda=0.83~\mathrm{GeV}$ support the interpretation of this
solution as a loosely bound molecular candidate dominated by
$\Lambda_b\Sigma_b$ within the present OBE model.

The other two sets consist of complex-energy poles near the
$\Lambda_b\Sigma_b^{*}$ and $\Sigma_b\Sigma_b$ thresholds,
respectively. For the second set, as the cutoff increases from
$0.91$ to $1.02~\mathrm{GeV}$, the pole mass decreases from
$11450.40$ to $11442.10~\mathrm{MeV}$, lying between $2.60$
and $10.90~\mathrm{MeV}$ below the $\Lambda_b\Sigma_b^{*}$
threshold of $11453.00~\mathrm{MeV}$.
The width $\Gamma$ ranges from $0.78$ to $2.00~\mathrm{MeV}$,
and the complex root-mean-square radius changes from
$(1.73+1.00\,i)$ to $(1.01+0.58\,i)~\mathrm{fm}$.
The tabulated relative channel contributions indicate
that the $\Lambda_b\Sigma_b^{*}({}^{3}S_1)$ and
$\Lambda_b\Sigma_b^{*}({}^{3}D_1)$ components dominate
the complex-scaled eigenvectors associated with these poles.

For the third set, as the cutoff increases from $0.80$ to
$1.10~\mathrm{GeV}$, the pole mass decreases from $11622.90$
to $11616.10~\mathrm{MeV}$, lying between $3.90$ and
$10.70~\mathrm{MeV}$ below the $\Sigma_b\Sigma_b$ threshold
of $11626.80~\mathrm{MeV}$.
The width ranges from $0.48$ to $2.86~\mathrm{MeV}$, and the
complex root-mean-square radius changes from $(3.73+2.15\,i)$
to $(1.43+0.82\,i)~\mathrm{fm}$.
The tabulated relative channel contributions indicate
that the $\Sigma_b\Sigma_b({}^{3}S_1)$ and
$\Sigma_b\Sigma_b({}^{3}D_1)$ components dominate
the complex-scaled eigenvectors associated with these poles.

Although both sets of poles lie below their respective
dominant-channel thresholds, their real energies remain above
the lowest two-body threshold. Coupling to the lower open
channels gives these poles finite widths in the present
two-body model. Their interpretation as near-threshold
resonance candidates is further examined through the
stability of the pole positions under changes in the
complex scaling angle.

\begin{figure}[htbp]
\centering
\includegraphics[width=0.96\linewidth]{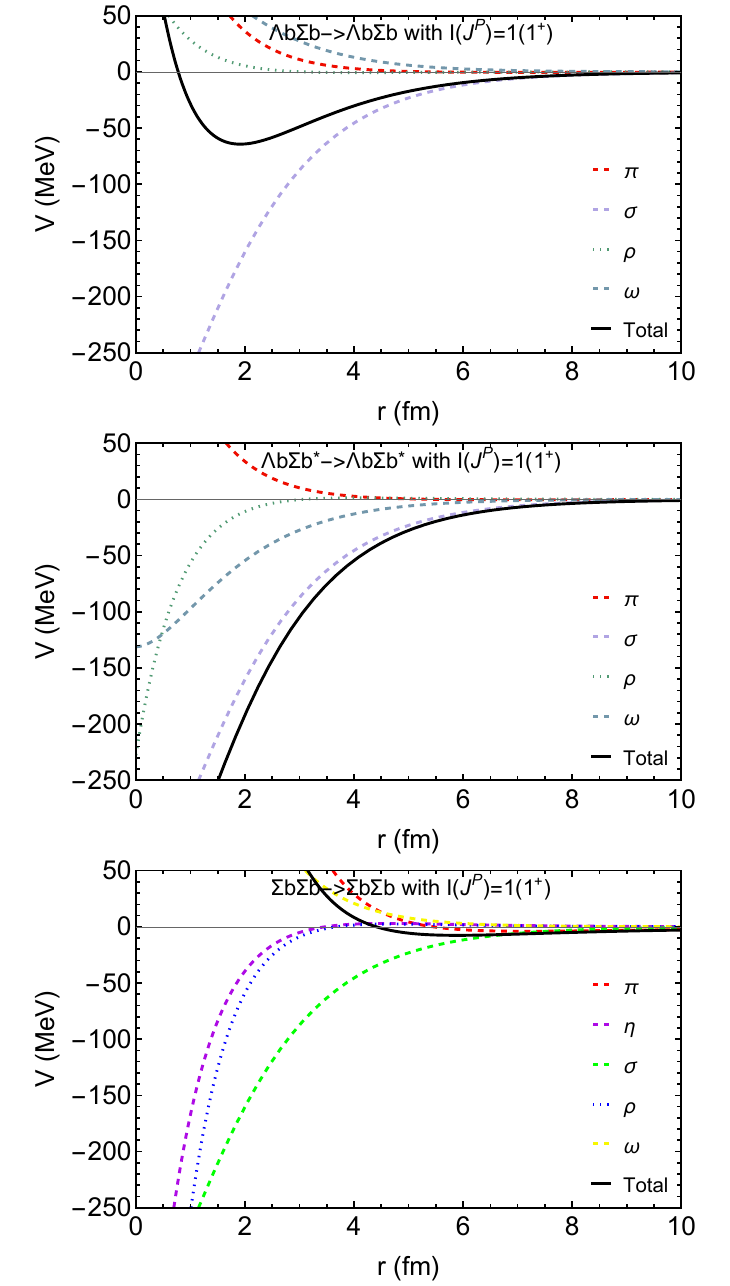}
\vspace{-0.5cm}
\caption{\label{fig:BB-VR}
Diagonal coordinate-space effective potentials for the coupled
$\Lambda_b\Sigma_b$, $\Lambda_b\Sigma_b^{*}$, and $\Sigma_b\Sigma_b$
channels with $I(J^P)=1(1^{+})$. The top, middle, and bottom panels
correspond to the $\Lambda_b\Sigma_b\to\Lambda_b\Sigma_b$,
$\Lambda_b\Sigma_b^{*}\to\Lambda_b\Sigma_b^{*}$, and
$\Sigma_b\Sigma_b\to\Sigma_b\Sigma_b$ channels, respectively. Each
panel shows the individual light-meson exchange contributions and the
total one-boson-exchange (OBE) potential. The horizontal axis shows
the separation $r$ between the two baryons in fm, and the vertical
axis shows the effective potential $V(r)$ in MeV. The solid horizontal
line marks $V(r)=0$. All potentials are evaluated at a cutoff of
$\Lambda=1.00~\mathrm{GeV}$.
}
\end{figure}

\begin{figure}[htbp]
\centering
\includegraphics[width=\linewidth]{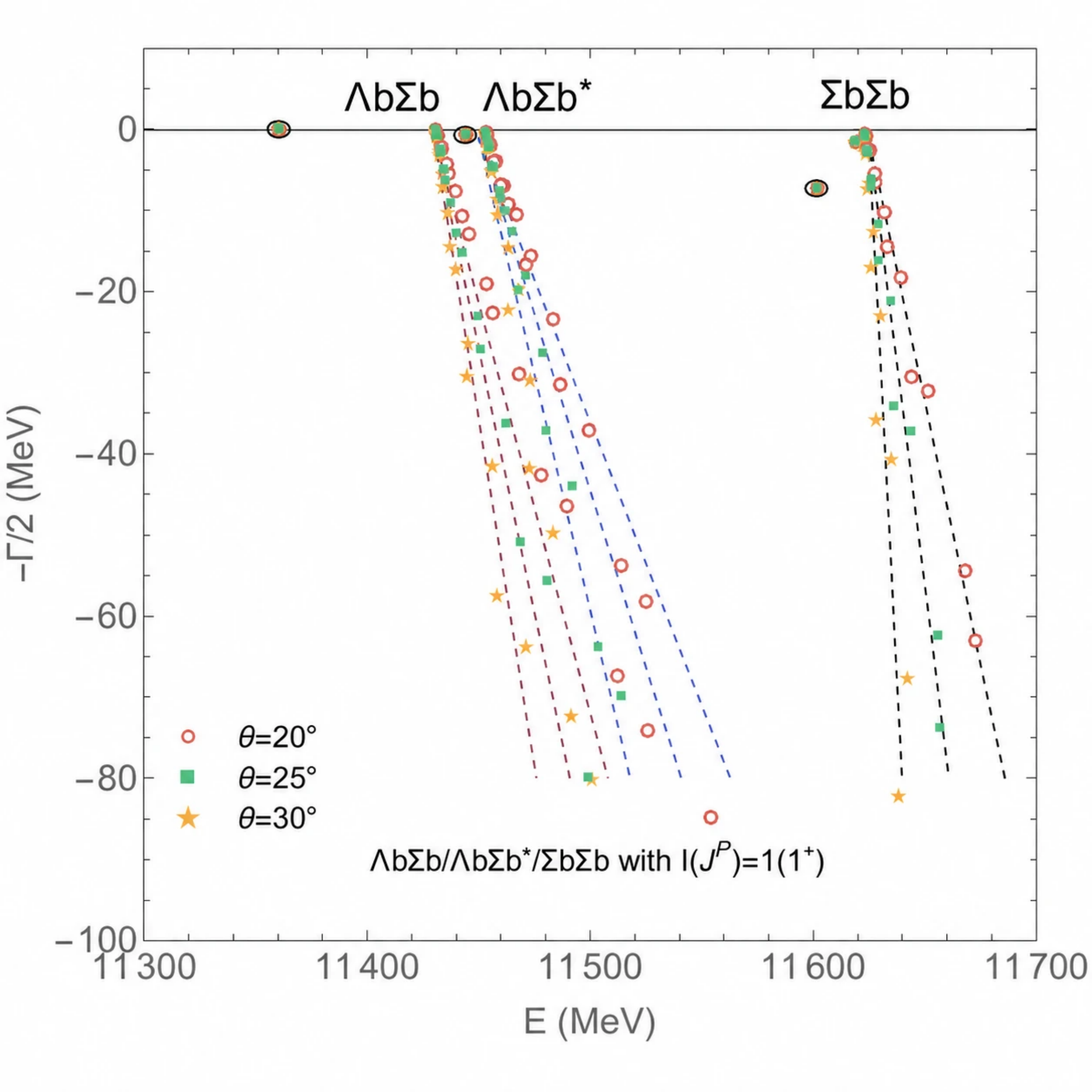}
\vspace{-1cm}
\caption{\label{fig:BB-CSM-system}
Complex-scaled energy spectrum of the coupled
$\Lambda_b\Sigma_b$, $\Lambda_b\Sigma_b^{*}$, and $\Sigma_b\Sigma_b$
channels with $I(J^P)=1(1^{+})$ at a cutoff of
$\Lambda=1.00~\mathrm{GeV}$. Open red circles, filled green
squares, and orange stars denote the energy eigenvalues obtained at
complex scaling angles of $\theta=20^\circ$, $25^\circ$, and $30^\circ$,
respectively. The $\Lambda_b\Sigma_b$, $\Lambda_b\Sigma_b^{*}$, and
$\Sigma_b\Sigma_b$ thresholds are marked. The sequences of points that
extend from each threshold and rotate as $\theta$ varies trace the
continuum spectrum. Isolated points whose positions remain relatively
stable as $\theta$ varies are candidate bound-state or resonance poles.
Black ellipses highlight isolated eigenvalues that remain
approximately stationary as $\theta$ varies.
This representative spectrum illustrates the characteristic
features of the complex scaling method.
The horizontal and vertical axes show $\operatorname{Re}E$
and $\operatorname{Im}E$, respectively, both in MeV.
At a resonance pole, $\operatorname{Im}E=-\Gamma/2$.
}
\end{figure}

To clarify how subthreshold bound states and near-threshold resonances form,
we decompose the effective potential in each diagonal channel into its
meson-exchange contributions, as shown in Fig.~\ref{fig:BB-VR}. In the
$\Lambda_b\Sigma_b \to \Lambda_b\Sigma_b$ channel, the total potential
is repulsive at short distances and attractive at intermediate distances.
This behavior suggests that binding in this channel is governed primarily
by the competition between intermediate-range attraction and short-range
repulsion. The channel probabilities in Tab.~\ref{tab:bottom-coupled-channel}
indicate that the $S$-wave component of the $\Lambda_b\Sigma_b$ channel
dominates the state associated with the pole near the lowest threshold.
As the cutoff parameter increases, both the pole mass and the root-mean-square
radius decrease, indicating that the shallow bound state evolves into a
more compact molecular configuration.

In the $\Lambda_b\Sigma_b^{*} \to \Lambda_b\Sigma_b^{*}$ channel,
$\sigma$ exchange provides most of the intermediate-range attraction.
The $\rho$- and $\omega$-exchange contributions enhance the overall
attraction, while $\pi$ exchange is predominantly repulsive. The resulting
attraction is consistent with the dominance of the $\Lambda_b\Sigma_b^{*}$
channel in the second group of poles listed in
Tab.~\ref{tab:bottom-coupled-channel}. These poles lie just below the
$\Lambda_b\Sigma_b^{*}$ threshold and above the lowest threshold,
that of the $\Lambda_b\Sigma_b$ channel. They can therefore be interpreted
as near-threshold quasibound states dominated by the
$\Lambda_b\Sigma_b^{*}$ channel. Coupling to the open $\Lambda_b\Sigma_b$
channel gives these states finite widths.

In the $\Sigma_b\Sigma_b \to \Sigma_b\Sigma_b$ channel, competition among
the meson-exchange contributions is more pronounced. The $\pi$- and
$\omega$-exchange contributions partially offset the attraction from
$\sigma$, $\eta$, and $\rho$ exchange, leaving a relatively shallow
attractive well at intermediate distances. For the third group of poles
in Tab.~\ref{tab:bottom-coupled-channel}, the $S$- and $D$-wave components
of the $\Sigma_b\Sigma_b$ channel together account for most of the wave
function. This composition indicates that the poles are closely associated
with the $\Sigma_b\Sigma_b$ channel, which has the highest of the three
thresholds. The sizable $D$-wave component indicates appreciable $S$-$D$ 
mixing. The proximity of the poles to the $\Sigma_b\Sigma_b$ threshold
and the presence of open lower channels at these energies favor interpreting
this structure as a near-threshold resonance candidate.

In Fig.~\ref{fig:BB-CSM-system}, the sequences of points
extending from the respective thresholds represent the continuum
spectrum and rotate as the complex scaling angle $\theta$ varies.
Isolated eigenvalues that remain approximately stationary
illustrate the criterion used to identify candidate bound-state
and resonance poles.

In the numerical results listed in
Tab.~\ref{tab:bottom-coupled-channel}, we find a bound-state
candidate dominated by the $\Lambda_b\Sigma_b$ channel and
two resonance candidates dominated by the
$\Lambda_b\Sigma_b^{*}$ and $\Sigma_b\Sigma_b$ channels,
respectively.

The diagonal effective potentials in Fig.~\ref{fig:BB-VR}
provide qualitative insight into the interaction mechanisms
underlying the formation of candidate states.
The complex-scaled spectrum in Fig.~\ref{fig:BB-CSM-system}
illustrates the procedure for identifying isolated poles.
For the quantitative characterization of the molecular
candidates, we examine the pole positions, channel compositions,
root-mean-square radii, and widths, together with their
cutoff dependence, as reported in
Tab.~\ref{tab:bottom-coupled-channel}.
%%%Attraction in the diagonal potentials provides a dynamical basis for pole formation. The channel probabilities, the finite widths of the resonance candidates, and the $S$-$D$ mixing further indicate that coupled-channel effects play an important role in the formation of these near-threshold structures.
The attractive regions of the diagonal potentials are consistent with the dominant channel components of the near-threshold poles. In the present two-body model, coupling to the lower open channels gives the resonance candidates finite widths, while their sizable $D$-wave components indicate appreciable $S$-$D$ mixing.

\subsection{Single-channel hidden-bottom $\Lambda_b\bar{\Sigma}_b$ six-quark molecular system}
Tab.~\ref{tab:bar-single-bottom-channel} gives the results of the
single-channel calculation for the $\Lambda_b\bar{\Sigma}_b$ system
with $I^G(J^{PC})=1^{+}(0^{--})$.
For the cutoff values $\Lambda=0.87$, $0.93$, and
$0.99~\mathrm{GeV}$, we obtain bound-state solutions below the
$\Lambda_b\bar{\Sigma}_b$ threshold of $11432.80~\mathrm{MeV}$.
The corresponding binding energies are $2.20$, $5.40$, and
$14.10~\mathrm{MeV}$, respectively.
As $\Lambda$ increases, the pole mass decreases from
$11430.60$ to $11418.70~\mathrm{MeV}$, while the
root-mean-square radius $r_{\mathrm{RMS}}$ decreases from
$3.71$ to $1.04~\mathrm{fm}$.
The state thus becomes more deeply bound and more compact.

Since $\Lambda_b\bar{\Sigma}_b({}^{1}S_0)$ is the only channel
included in the calculation, its probability is $100\%$.
The solution at $\Lambda=0.87~\mathrm{GeV}$ has a small
binding energy and a relatively large root-mean-square radius,
consistent with the expected properties of a loosely bound
hadronic molecule. These results support its interpretation
as a hidden-bottom $\Lambda_b\bar{\Sigma}_b$ molecular
candidate within the present OBE model.

\begin{table}[htbp]
\centering
\caption{\label{tab:bar-single-bottom-channel}
Numerical results for the single-channel hidden-bottom
$\Lambda_b\bar{\Sigma}_b$ system with $I^{G}(J^{PC})=1^{+}(0^{--})$.
The cutoff parameter $\Lambda$ is given in GeV, the pole mass
$E$ in MeV, and the root-mean-square radius $r_{\mathrm{RMS}}$
in fm.
The two-body threshold is $11432.80~\mathrm{MeV}$.
$P({}^{1}S_0)$ denotes the probability (in percent)
of the $\Lambda_b\bar{\Sigma}_b({}^{1}S_0)$ component.
}
\renewcommand{\arraystretch}{1.1}
%%%\scalebox{0.9}{
\begin{tabular}{c|cccc}
\hline
\hline
$I^{G}(J^{PC})$ ~~&~~ $\Lambda$ ~~&~~ $E$ ~~&~~ $r_{\mathrm{RMS}}$ ~~&~~ $P({}^{1}S_0)$ \\
\hline
\multirow{3}{*}{$1^+(0^{--})$}
~&~ $0.87$
~&~ $11430.60$
~&~ $3.71$
~& $100$ \\
& $0.93$
& $11427.40$
& $1.61$
& $100$\\
& $0.99$
& $11418.70$
& $1.04$
& $100$ \\
\hline
\hline
\end{tabular}
%%%}
\end{table}

\begin{figure}[htbp]
\centering
\includegraphics[width=\linewidth]{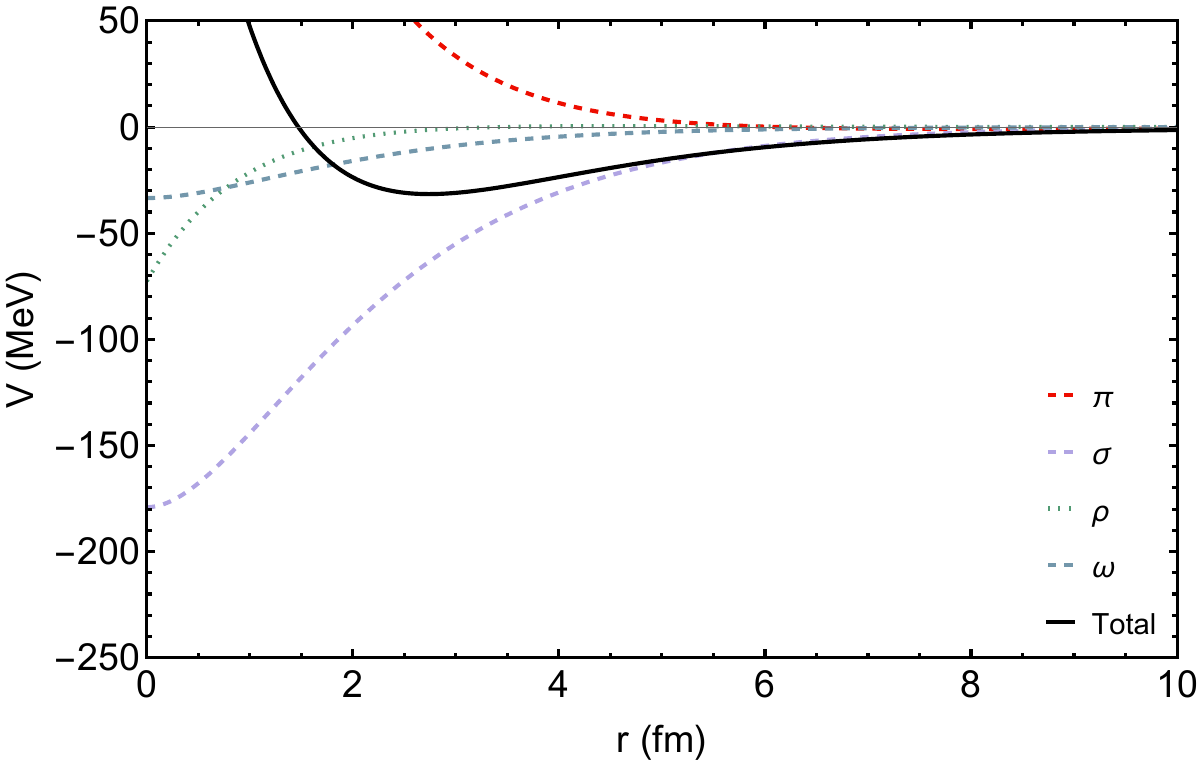}
\vspace{-0.8cm}
\caption{\label{fig:bar-single-channel-potential}
Coordinate-space effective potential for the single-channel
$\Lambda_b\bar{\Sigma}_b$ system with $I^G(J^{PC})=1^{+}(0^{--})$ at a
cutoff of $\Lambda=1.00~\mathrm{GeV}$. The curves show the individual
contributions from $\pi$, $\sigma$, $\rho$, and $\omega$ exchange,
together with the total one-boson-exchange (OBE) potential. The
horizontal axis shows the baryon-antibaryon separation $r$ in fm, and
the vertical axis shows the effective potential $V(r)$ in MeV. The
solid horizontal line marks $V(r)=0$.
}
\end{figure}

Fig.~\ref{fig:bar-single-channel-potential} shows how the individual
meson-exchange contributions compete in this channel. Pion exchange is
repulsive and weakens binding. By contrast, $\sigma$ exchange is attractive
throughout the region where the interaction is appreciable and provides
the strongest attraction. It is the main source of intermediate-range
attraction in this channel. The attractive $\rho$-exchange potential has
a shorter range and contributes mainly at short to intermediate distances.
The weaker attraction from $\omega$ exchange further enhances the
attractive component of the effective potential.

The total potential is repulsive at short distances and becomes attractive
at intermediate distances, where it forms a shallow well. Pion exchange
is the main contributor to the short-range repulsion, while $\sigma$
exchange dominates the intermediate-range attraction. The resulting net
attraction is modest. It supports a tentative interpretation of the
near-threshold state as a candidate whose properties are sensitive to the
model parameters and channel coupling. Evidence for a stable molecular
state bound by a well-established mechanism remains limited.

\subsection{Hidden-bottom six-quark molecular systems}

\begin{figure}[htbp]
\centering
\includegraphics[width=\linewidth]{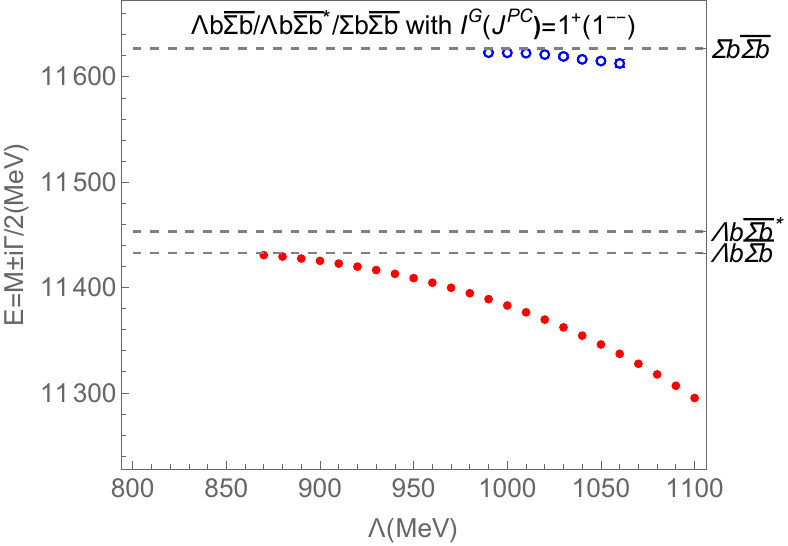}
\vspace{-0.8cm}
\caption{\label{fig:bar-BB-mass}
Pole masses as functions of the cutoff parameter $\Lambda$ in
the $I^G(J^{PC})=1^{+}(1^{--})$ sector of the hidden-bottom
baryon-antibaryon system with coupled $\Lambda_b\bar{\Sigma}_b$,
$\Lambda_b\bar{\Sigma}_b^{*}$, and $\Sigma_b\bar{\Sigma}_b$ channels.
The three horizontal dashed lines mark the $\Lambda_b\bar{\Sigma}_b$,
$\Lambda_b\bar{\Sigma}_b^{*}$, and $\Sigma_b\bar{\Sigma}_b$ thresholds.
Filled red circles denote bound-state solutions below the lowest
threshold. Open blue circles denote poles near the higher
$\Sigma_b\bar{\Sigma}_b$ threshold. The horizontal axis shows the
cutoff $\Lambda$, and the vertical axis shows the pole mass. Both axes
are in MeV.
}
\end{figure}

Fig.~\ref{fig:bar-BB-mass} shows how the pole masses vary with the
cutoff parameter $\Lambda$ in the $I^G(J^{PC})=1^{+}(1^{--})$ sector
of the hidden-bottom baryon-antibaryon system. The calculation couples
the $\Lambda_b\bar{\Sigma}_b$, $\Lambda_b\bar{\Sigma}_b^{*}$, and
$\Sigma_b\bar{\Sigma}_b$ channels. One set of poles lies below the
lowest threshold, $\Lambda_b\bar{\Sigma}_b$. The pole mass decreases
as $\Lambda$ increases, suggesting that the system may support a
subthreshold bound state for natural values of the cutoff.

A second set of poles appears near the higher $\Sigma_b\bar{\Sigma}_b$
threshold. At these energies, the lower $\Lambda_b\bar{\Sigma}_b$ and
$\Lambda_b\bar{\Sigma}_b^{*}$ channels are already open. The proximity
of these poles to the $\Sigma_b\bar{\Sigma}_b$ threshold and the presence
of the open channels motivate their interpretation as a near-threshold
resonance candidate. This interpretation can be assessed using the
complex-scaled energy spectrum, the calculated two-body
width, and the relative channel contributions.

\begin{table*}[htbp]
\centering

\caption{\label{tab:bottom-bar-coupled-channel}
Numerical results for the coupled $\Lambda_b\bar{\Sigma}_b$,
$\Lambda_b\bar{\Sigma}_b^{*}$, and $\Sigma_b\bar{\Sigma}_b$ channels
in the $I^G(J^{PC})=1^{+}(1^{--})$ sector of the hidden-bottom
baryon-antibaryon system.
The cutoff parameter $\Lambda$ is given in GeV, the absolute
pole energy $E$ in MeV, and the root-mean-square radius
$r_{\mathrm{RMS}}$ in fm.
The corresponding two-body thresholds are $11432.80$,
$11453.00$, and $11626.80~\mathrm{MeV}$, respectively.
For complex-energy poles, the width is given by
$\Gamma=-2\,\operatorname{Im}(E)$.
The last column lists the channel probabilities for bound
states and the relative channel contributions for resonances,
both expressed in percent and denoted by $W$, in the following order:
$\Lambda_b\bar{\Sigma}_b({}^{3}S_1)$,
$\Lambda_b\bar{\Sigma}_b({}^{3}D_1)$,
$\Lambda_b\bar{\Sigma}_b^{*}({}^{3}S_1)$,
$\Lambda_b\bar{\Sigma}_b^{*}({}^{3}D_1)$,
$\Sigma_b\bar{\Sigma}_b({}^{3}S_1)$, and
$\Sigma_b\bar{\Sigma}_b({}^{3}D_1)$.
The real-valued channel contributions for resonances
should not be interpreted as ordinary probabilities.
For resonances, the tabulated RMS radii are complex and should
not be interpreted directly as the real-valued spatial extent
of stable bound states.
}

%%%\resizebox{\linewidth}{!}{
\begin{tabular}{c|cccc}  
\hline
\hline
~~ $I^G(J^{PC})$~~&~~ $\Lambda$ ~~&~~ $E$ ~~&~~ $r_{\mathrm{RMS}}$ ~~&~~ $W({}^{3}S_1/{}^{3}D_1/{}^{3}S_1/{}^{3}D_1/{}^{3}S_1/{}^{3}D_1)$ ~~\\
\hline
\multirow{3}{*}{$1^+(1^{--})$}
& $0.87$
& $11430.70$
& $3.97$
& $83.20/10.96/1.75/0.13/1.48/2.48$ \\
& $0.91$
& $11422.70$
& $1.34$
& $65.13/22.75/7.73/0.70/2.42/1.27$\\
& $0.95$
& $11409.00$
& $1.01$
& $61.93/24.48/9.32/0.92/2.84/0.51$ \\
\hline
\multirow{3}{*}{$1^+(1^{--})$}
~~~&~~~ $0.99$
~~~&~~~ $11622.90-0.30i$
~~~&~~~ $2.73+1.58i$
~~~& $1.61/2.57/0.01/0.03/64.31/31.47$ \\
& $1.01$
& $11622.40-0.34i$
& $1.94+1.12i$
& $1.29/2.18/0.01/0.02/59.33/37.17$\\
& $1.03$
& $11616.40-0.86i$
& $1.10+0.63i$
& $3.22/2.37/0.07/0.04/52.46/41.85$ \\
\hline
\hline
\end{tabular}
%%%}
\end{table*}

Tab.~\ref{tab:bottom-bar-coupled-channel} lists two representative sets
of poles in the $I^G(J^{PC})=1^{+}(1^{--})$ sector of the hidden-bottom
baryon-antibaryon system. The calculation includes the coupled
$\Lambda_b\bar{\Sigma}_b$, $\Lambda_b\bar{\Sigma}_b^{*}$, and
$\Sigma_b\bar{\Sigma}_b$ channels.
For the cutoff values $\Lambda=0.87$, $0.91$, and
$0.95~\mathrm{GeV}$, the first set consists of bound-state poles
below the lowest $\Lambda_b\bar{\Sigma}_b$ threshold of
$11432.80~\mathrm{MeV}$.
The corresponding binding energies are $2.10$, $10.10$, and
$23.80~\mathrm{MeV}$, respectively.
As $\Lambda$ increases, the pole mass decreases from $11430.70$
to $11409.00~\mathrm{MeV}$, while the root-mean-square radius
$r_{\mathrm{RMS}}$ decreases from $3.97$ to $1.01~\mathrm{fm}$,
indicating that the state becomes more compact.

The combined probability of the
$\Lambda_b\bar{\Sigma}_b({}^{3}S_1)$ and
$\Lambda_b\bar{\Sigma}_b({}^{3}D_1)$ components decreases from
$94.16\%$ to $86.41\%$ as the cutoff increases.
Nevertheless, the $\Lambda_b\bar{\Sigma}_b$ channel remains
dominant for all three representative cutoff values.
The $D$-wave probability in this channel increases from
$10.96\%$ to $24.48\%$, indicating a substantial $D$-wave
admixture. The small binding energy and large root-mean-square
radius at $\Lambda=0.87~\mathrm{GeV}$ support the interpretation
of this solution as a loosely bound molecular candidate dominated
by $\Lambda_b\bar{\Sigma}_b$ within the present OBE model.

The second set consists of complex-energy poles near the
$\Sigma_b\bar{\Sigma}_b$ threshold.
As the cutoff increases from $0.99$ to $1.03~\mathrm{GeV}$,
the pole mass decreases from $11622.90$ to $11616.40~\mathrm{MeV}$,
lying between $3.90$ and $10.40~\mathrm{MeV}$ below the
$\Sigma_b\bar{\Sigma}_b$ threshold of $11626.80~\mathrm{MeV}$.
The width $\Gamma$ ranges from $0.60$ to $1.72~\mathrm{MeV}$,
and the complex root-mean-square radius changes from
$(2.73+1.58\,i)$ to $(1.10+0.63\,i)~\mathrm{fm}$.
The tabulated relative channel contributions indicate
that the $\Sigma_b\bar{\Sigma}_b({}^{3}S_1)$ and
$\Sigma_b\bar{\Sigma}_b({}^{3}D_1)$ components dominate
the complex-scaled eigenvectors associated with these poles.
Although these poles lie below the $\Sigma_b\bar{\Sigma}_b$
threshold, the two lower channels are open at these energies.
Their finite widths and relative stability under changes in the
complex scaling angle support their interpretation as
near-threshold resonance candidates within the present
two-body framework.

\begin{figure}[htbp]
\centering
\includegraphics[width=0.92\linewidth]{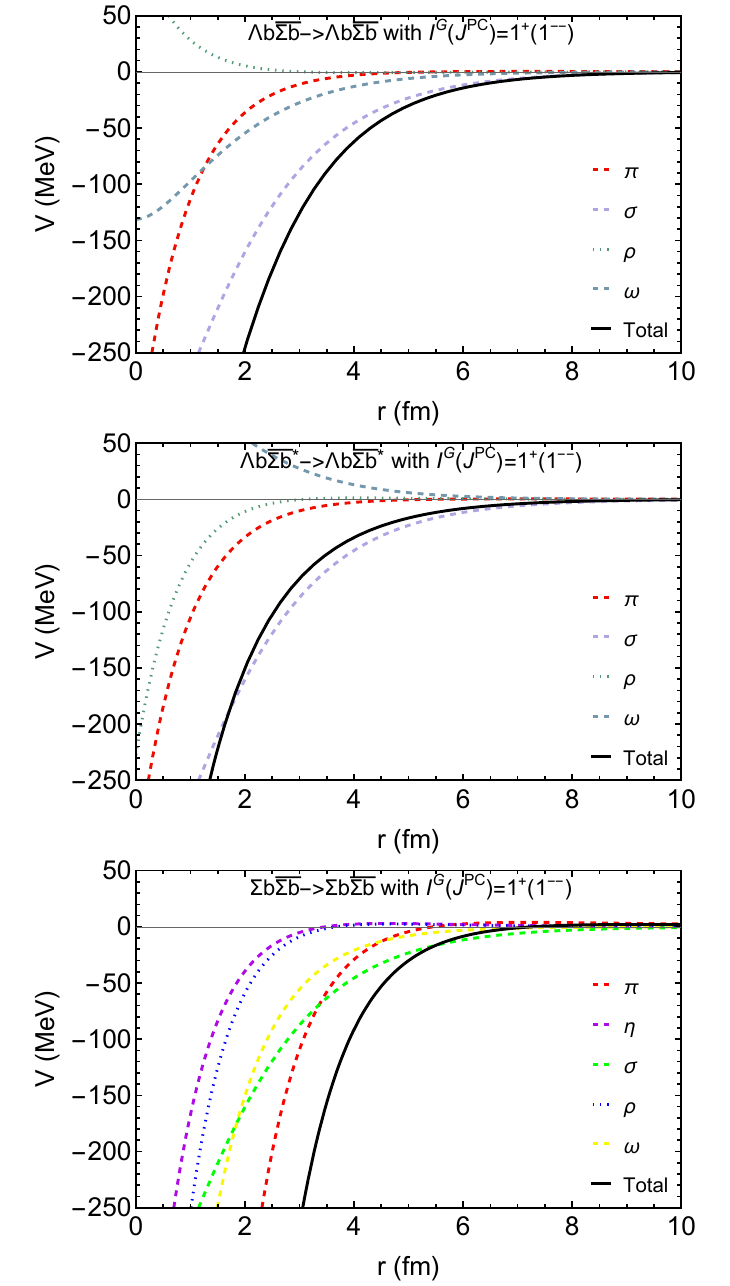}
\vspace{-0.5cm}
\caption{\label{fig:BBbar-VR}
Coordinate-space effective potentials for the three diagonal
channels of the coupled-channel hidden-bottom baryon-antibaryon system
with $I^G(J^{PC})=1^{+}(1^{--})$. The top, middle, and bottom panels
correspond to the $\Lambda_b\bar{\Sigma}_b \to \Lambda_b\bar{\Sigma}_b$,
$\Lambda_b\bar{\Sigma}_b^{*} \to \Lambda_b\bar{\Sigma}_b^{*}$, and
$\Sigma_b\bar{\Sigma}_b \to \Sigma_b\bar{\Sigma}_b$ channels,
respectively. Each panel shows the contributions from individual
light-meson exchanges and the total one-boson-exchange (OBE) potential.
The horizontal axis gives the baryon-antibaryon separation $r$ in
$\mathrm{fm}$, and the vertical axis gives the effective potential
$V(r)$ in $\mathrm{MeV}$. The solid horizontal line marks $V(r)=0$.
All potentials are evaluated at a cutoff of $\Lambda=1.00~\mathrm{GeV}$.
}
\end{figure}

\begin{figure}[htbp]
\centering
\includegraphics[width=0.92\linewidth]{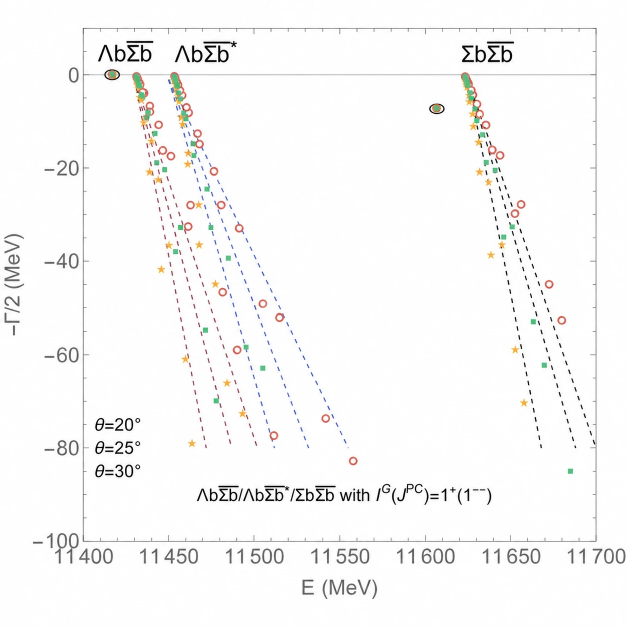}
\vspace{-1cm}
\caption{\label{fig:BBbar-CSM-system}
Complex-scaled energy spectrum of the hidden-bottom
baryon-antibaryon system with $I^G(J^{PC})=1^{+}(1^{--})$ and coupled
$\Lambda_b\bar{\Sigma}_b$, $\Lambda_b\bar{\Sigma}_b^{*}$, and
$\Sigma_b\bar{\Sigma}_b$ channels at a cutoff of
$\Lambda=1.00~\mathrm{GeV}$. Open red circles, filled green
squares, and orange stars denote the energy eigenvalues obtained at
complex scaling angles of $\theta=20^\circ$, $25^\circ$, and $30^\circ$,
respectively. The thresholds of all three channels are marked.
The sequences of points extending from the respective thresholds rotate
as $\theta$ varies and trace out the continuum spectrum. Isolated points
that remain relatively stable as $\theta$ varies are candidate poles
associated with bound states or resonances.
Black ellipses highlight isolated eigenvalues that remain
approximately stationary as $\theta$ varies.
This representative spectrum illustrates the characteristic
features of the complex scaling method.
The horizontal and vertical axes show $\operatorname{Re}E$
and $\operatorname{Im}E$, respectively, both in MeV.
At a resonance pole, $\operatorname{Im}E=-\Gamma/2$.
}
\end{figure}

To further examine how subthreshold bound states and near-threshold
resonances form in the hidden-bottom baryon-antibaryon system, we again
decompose the effective potential in each diagonal channel into its
meson-exchange contributions, as shown in Fig.~\ref{fig:BBbar-VR}.
Replacing a baryon by its antibaryon
introduces a $G$-parity transformation that reverses the sign of some
meson-exchange potentials. The resulting balance between attractive and
repulsive contributions therefore differs from that in the double-bottom
baryon-baryon system.

In the $\Lambda_b\bar{\Sigma}_b \to \Lambda_b\bar{\Sigma}_b$ channel,
$\pi$, $\sigma$, and $\omega$ exchange are attractive, while $\rho$
exchange is predominantly repulsive. The net potential is appreciably
attractive over the range of separations where the interaction is
strongest. This attraction supports the formation of a bound state near
the lowest threshold. The channel probabilities in
Tab.~\ref{tab:bottom-bar-coupled-channel} indicate that the state
associated with the first group of poles is dominated by the $S$-wave
component of $\Lambda_b\bar{\Sigma}_b$, with a $D$-wave admixture.
As the cutoff parameter increases, the pole mass decreases and the
root-mean-square radius decreases from $3.97~\mathrm{fm}$ to
$1.01~\mathrm{fm}$. These trends indicate that the state evolves from
a weakly bound, spatially extended molecule into a more compact
molecular configuration. We therefore interpret this group of poles
as evidence for a candidate subthreshold bound state dominated by
$\Lambda_b\bar{\Sigma}_b$.

%%%In the $\Lambda_b\bar{\Sigma}_b^{*} \to \Lambda_b\bar{\Sigma}_b^{*}$ channel, the total potential is also attractive. This attraction suggests that the diagonal interaction alone could support a near-threshold structure. Our calculation, however, yields no resonance pole near this threshold. We therefore interpret the attraction in this channel primarily as a contribution to the coupled-channel dynamics, with no distinct molecular state dominated by $\Lambda_b\bar{\Sigma}_b^{*}$ emerging in the calculation.

In the $\Lambda_b\bar{\Sigma}_b^{*} \to \Lambda_b\bar{\Sigma}_b^{*}$ channel, the diagonal potential is also attractive. In the cutoff range examined, we find no resonance pole near this threshold.

In the $\Sigma_b\bar{\Sigma}_b \to \Sigma_b\bar{\Sigma}_b$ channel,
$\pi$, $\eta$, $\sigma$, $\rho$, and $\omega$ exchange each make a net
attractive contribution over the range of separations where the
interaction is appreciable. Together they produce a relatively deep
potential well. For the second group of poles in
Tab.~\ref{tab:bottom-bar-coupled-channel}, the $S$- and $D$-wave
components of $\Sigma_b\bar{\Sigma}_b$ account for most of the wave function, with the $S$ wave providing the larger contribution. 
%%%This composition indicates that tensor-force-induced $S$-$D$ mixing plays an important role in the formation of the state. 
The imaginary parts of the pole energies give two-body widths ranging from approximately $0.60$ to $1.72~\mathrm{MeV}$. 
These widths are consistent with a relatively narrow near-threshold resonance candidate. The poles lie near the higher $\Sigma_b\bar{\Sigma}_b$ threshold, where the lower-lying $\Lambda_b\bar{\Sigma}_b$ and $\Lambda_b\bar{\Sigma}_b^{*}$ channels are already open. 
Coupling to these open channels allows the state to decay into them, giving rise to resonance poles in the complex energy plane.

In Fig.~\ref{fig:BBbar-CSM-system}, the sequences of points
extending from the respective thresholds represent the continuum
spectrum and rotate as the complex scaling angle $\theta$ varies.
Isolated eigenvalues that remain approximately stationary
illustrate the criterion used to identify candidate bound-state
and resonance poles.

The numerical results in
Tab.~\ref{tab:bottom-bar-coupled-channel} yield a bound-state
candidate dominated by the $\Lambda_b\bar{\Sigma}_b$ channel
and a resonance candidate dominated by the
$\Sigma_b\bar{\Sigma}_b$ channel, with contributions
from both $S$ and $D$ waves.

The decomposition of the diagonal potentials shows that several meson
exchanges contribute to the attraction that supports pole formation in
this system. The pole positions and finite two-body widths indicate
the importance of coupling to the lower open channels.
The tabulated relative channel contributions also suggest
appreciable $S$-$D$ mixing in the complex-scaled eigenvectors.
The diagonal effective potentials in Fig.~\ref{fig:BBbar-VR}
provide a qualitative description of the interplay between
the attractive and repulsive interactions.
The complex-scaled spectrum in Fig.~\ref{fig:BBbar-CSM-system}
illustrates the identification of candidate poles.
Their quantitative properties are characterized by the
pole positions, channel compositions, root-mean-square
radii, and widths reported in
Tab.~\ref{tab:bottom-bar-coupled-channel},
together with their dependence on the cutoff parameter.

%%%\clearpage
\begin{table*}[!htb]
\centering
\caption{\label{tab:chap4summary}
Numerical results for molecular candidates in double-bottom
dibaryon systems and hidden-bottom baryon-antibaryon systems.
The pole masses and root-mean-square radii $r_{\mathrm{RMS}}$
are quoted at the endpoints of the cutoff intervals represented
in Tabs.~\ref{tab:bottom-single-channel}--\ref{tab:bottom-bar-coupled-channel},
whereas the width ranges give the minimum and maximum values
among the corresponding tabulated results.
Masses and widths are given in MeV and radii in fm.
For a pole at complex energy $E$, the width is given by
$\Gamma=-2\,\operatorname{Im}E$.
A dash (---) denotes a bound-state pole with zero width
within the present two-body model.
A check mark ($\checkmark$) indicates that the corresponding
pole trajectory supports a molecular candidate within
the present model.
For resonances, the tabulated complex radii should not
be interpreted directly as the real-valued spatial
extent of stable bound states.
}
%%%\resizebox{\textwidth}{!}{%
\begin{tabular}{cccccc}
\hline
\hline
Quantum numbers & System & Pole mass (MeV) & Width (MeV) & $r_{\mathrm{RMS}}$ (fm) & Molecular candidate  \\
\hline

\multirow{1}{*}{$1(0^{+})$}
&\multirow{1}{*}{$\Lambda_b\Sigma_b$}
& $11430.70\sim11418.70$ & --- & $3.55\sim1.02$ & $\checkmark$
\\

\hline

\multirow{3}{*}{$1(1^{+})$}
&\multirow{3}{*}{$\Lambda_b\Sigma_b/\Lambda_b\Sigma_b^*/\Sigma_b\Sigma_b$}
& $11430.60\sim11409.10$ & --- & $3.60\sim1.01$ & $\checkmark$
\\
& & $11450.40\sim11442.10$ & $0.78\sim2.00$ & $1.73+1.00i\sim1.01+0.58i$ & $\checkmark$
\\
& & $11622.90\sim11616.10$ & $0.48\sim2.86$ & $3.73+2.15i\sim1.43+0.82i$ & $\checkmark$
\\

\hline

\multirow{1}{*}{$1^+(0^{--})$}
&\multirow{1}{*}{$\Lambda_b\bar{\Sigma}_b$}
& $11430.60\sim11418.70$ & --- & $3.71\sim1.04$ & $\checkmark$
\\

\hline

\multirow{2}{*}{$1^+(1^{--})$}
&\multirow{2}{*}{$\Lambda_b\bar{\Sigma}_b/\Lambda_b\bar{\Sigma}_b^{*}/\Sigma_b\bar{\Sigma}_b$}
& $11430.70\sim11409.00$ & --- & $3.97\sim1.01$ & $\checkmark$
\\

& & $11622.90\sim11616.40$ & $0.60\sim1.72$ & $2.73+1.58i\sim1.10+0.63i$ & $\checkmark$
\\
%%%\addlinespace
\hline
\hline

\end{tabular}
%%%}
\end{table*} 

\begin{figure*}[!htb]
\centering
\includegraphics[width=0.92\textwidth]{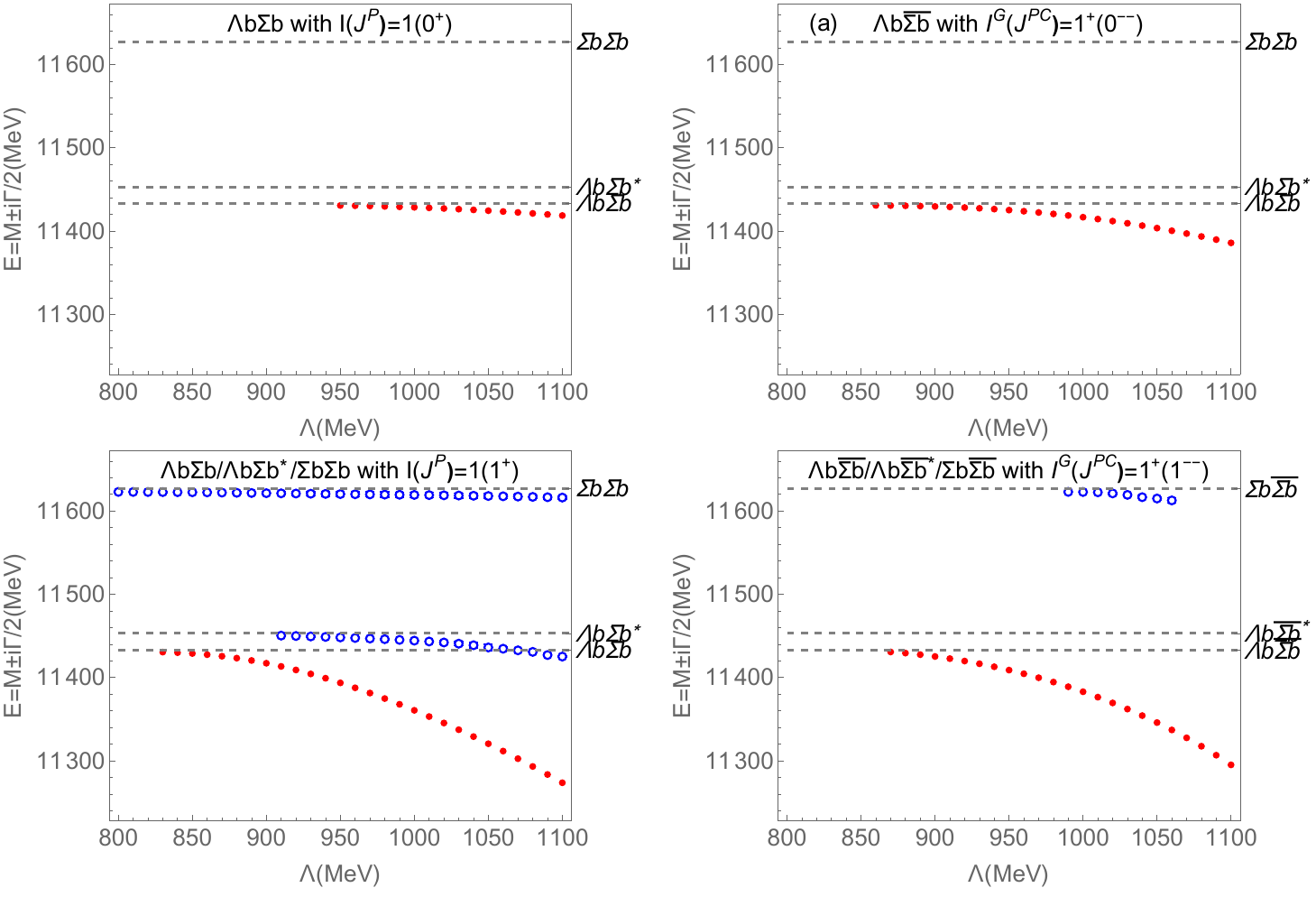}
\vspace{-0.6cm}
\caption{\label{fig:ALL_MASS}
Pole masses (vertical axis) as functions of the cutoff parameter
$\Lambda$ (horizontal axis) in open-bottom dibaryon and hidden-bottom
baryon-antibaryon systems. Both axes are in $\mathrm{MeV}$.
Upper left: $I(J^P)=1(0^+)$, $\Lambda_b\Sigma_b$ (single channel).
Upper right: $I^G(J^{PC})=1^+(0^{--})$, $\Lambda_b\bar{\Sigma}_b$
(single channel).
Lower left: $I(J^P)=1(1^+)$,
$\Lambda_b\Sigma_b/\Lambda_b\Sigma_b^{*}/\Sigma_b\Sigma_b$ (coupled channels).
Lower right: $I^G(J^{PC})=1^+(1^{--})$,
$\Lambda_b\bar{\Sigma}_b/\Lambda_b\bar{\Sigma}_b^{*}/\Sigma_b\bar{\Sigma}_b$
(coupled channels).
Horizontal dashed lines mark the corresponding two-body thresholds.
Filled red markers denote bound-state poles below the lowest threshold,
while open blue markers denote poles near the higher thresholds.}
\end{figure*}

\begin{figure*}[!ht]
\centering
\includegraphics[width=0.92\textwidth]{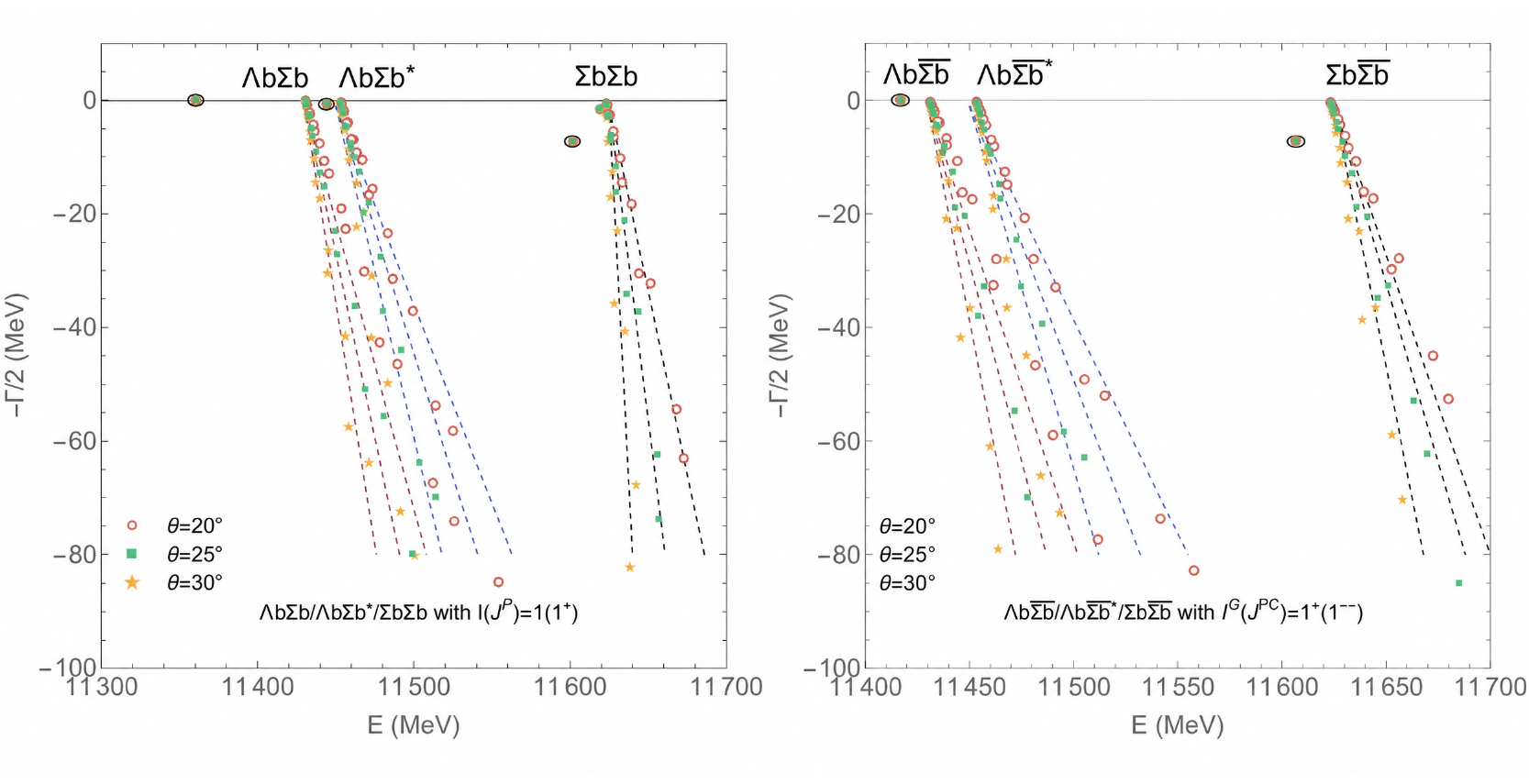}
\vspace{-1cm}

\caption{\label{fig:ALL_CSM}
Representative complex-scaled energy spectra of the
double-bottom dibaryon and hidden-bottom baryon-antibaryon
systems at a common cutoff of $\Lambda=1.00~\mathrm{GeV}$.
The left panel shows the coupled
$\Lambda_b\Sigma_b$, $\Lambda_b\Sigma_b^{*}$, and $\Sigma_b\Sigma_b$
channels with $I(J^P)=1(1^+)$.
The right panel shows the coupled
$\Lambda_b\bar{\Sigma}_b$, $\Lambda_b\bar{\Sigma}_b^{*}$, and
$\Sigma_b\bar{\Sigma}_b$ channels with
$I^{G}(J^{PC})=1^{+}(1^{--})$.
Open red circles, filled green squares, and orange stars
denote energy eigenvalues obtained at complex scaling
angles of $\theta=20^\circ$, $25^\circ$, and $30^\circ$,
respectively.
The sequences of eigenvalues extending from the thresholds
and rotating with $\theta$ represent the discretized continuum.
The black ellipses are guides to the eye, highlighting
isolated eigenvalues obtained at different complex
scaling angles that approximately coincide in the
complex energy plane.
These spectra are presented to illustrate the qualitative
criterion for identifying candidate poles.
The highlighted eigenvalues have not been matched to
individual pole trajectories in Fig.~\ref{fig:ALL_MASS}.
The horizontal and vertical axes give
$\operatorname{Re}E$ and $\operatorname{Im}E$,
respectively, in $\mathrm{MeV}$.
At a resonance pole, $\operatorname{Im}E=-\Gamma/2$.
}

\end{figure*}

\begin{figure*}[!ht]
\centering
\includegraphics[width=0.92\textwidth]{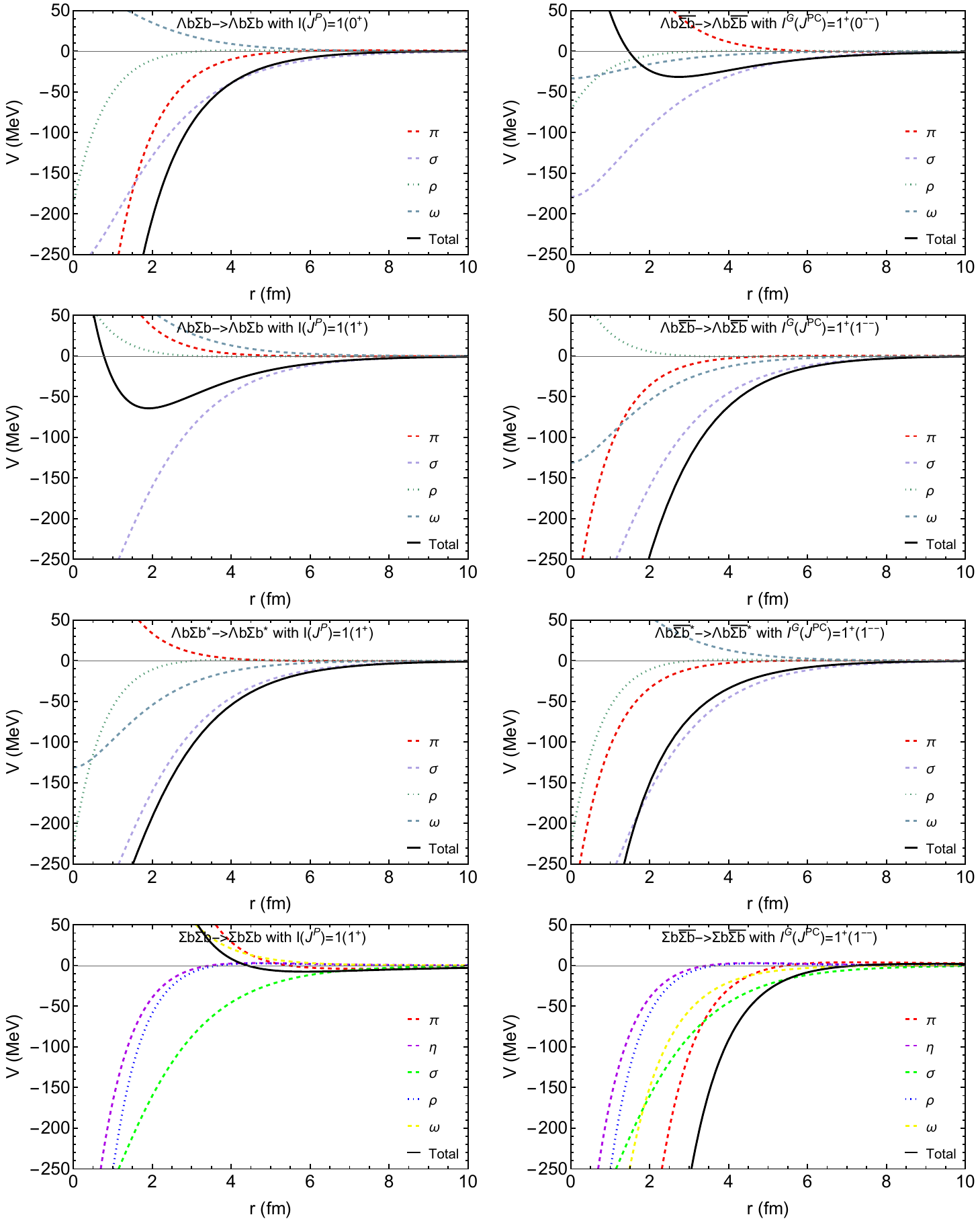}
\vspace{-0.5cm}
\caption{\label{fig:ALL_V-R}
Coordinate-space one-boson-exchange (OBE) effective potentials for
double-bottom dibaryon (left column) and hidden-bottom
baryon-antibaryon systems (right column).
The left column shows the single-channel $\Lambda_b\Sigma_b$ potential for
$I(J^P)=1(0^+)$ and the diagonal potentials for
$\Lambda_b\Sigma_b\to\Lambda_b\Sigma_b$,
$\Lambda_b\Sigma_b^{*}\to\Lambda_b\Sigma_b^{*}$, and
$\Sigma_b\Sigma_b\to\Sigma_b\Sigma_b$ in the $I(J^P)=1(1^+)$
coupled-channel system.
The right column shows the single-channel $\Lambda_b\bar{\Sigma}_b$
potential for $I^G(J^{PC})=1^+(0^{--})$ and the diagonal potentials for
$\Lambda_b\bar{\Sigma}_b\to\Lambda_b\bar{\Sigma}_b$,
$\Lambda_b\bar{\Sigma}_b^{*}\to\Lambda_b\bar{\Sigma}_b^{*}$, and
$\Sigma_b\bar{\Sigma}_b\to\Sigma_b\bar{\Sigma}_b$ in the
$I^G(J^{PC})=1^+(1^{--})$ coupled-channel system.
The dashed curves show the individual contributions from $\pi$, $\eta$,
$\sigma$, $\rho$, and $\omega$ exchange. The solid black curve shows the
total OBE potential. The horizontal axis gives the separation $r$ between
the two hadrons in $\mathrm{fm}$, and the vertical axis gives the effective
potential $V(r)$ in $\mathrm{MeV}$. The horizontal solid line marks
$V(r)=0$.
}
\end{figure*}

\section{Summary and Conclusions}
\label{sec:sum}
Within the one-boson-exchange (OBE) model, we impose heavy-quark symmetry
and chiral symmetry in constructing the effective interactions between
bottom baryons. We combine the Gaussian expansion method with complex
scaling to search for six-quark molecular candidates in double-bottom
baryon-baryon systems and hidden-bottom baryon-antibaryon systems.
Within a common two-body coupled-channel framework, we assess whether
these systems can support loosely bound hadronic molecules. Our
phenomenological analysis of subthreshold bound states and near-threshold
resonances uses bound-state energies, resonance pole positions, channel
compositions, and root-mean-square radii. We also examine the stability
of the pole positions as the complex scaling angle varies. All
quantitative results are conditional on the theoretical framework and
parameter range used here, and their spectroscopic interpretation
remains model dependent.

Tab.~\ref{tab:chap4summary} summarizes the pole masses, widths,
and root-mean-square radii of the molecular candidates identified
in this work. Fig.~\ref{fig:ALL_MASS} compares the cutoff dependence
of the pole masses in the four systems.

Fig.~\ref{fig:ALL_CSM} illustrates the characteristic
features of the complex scaling method, including the
rotation of the continuum and the identification of
approximately stationary isolated eigenvalues.
The quantitative properties of the selected molecular
candidates are summarized in Tab.~\ref{tab:chap4summary}. Fig.~\ref{fig:ALL_V-R} provides a comparison of the
single-channel and diagonal coupled-channel effective
potentials in the two sectors.

In the double-bottom sector, the single-channel calculation for
$\Lambda_b\Sigma_b$ with $I=1$ yields a bound state below threshold
for cutoff values in the natural range. Its root-mean-square radius
is generally consistent with the length scale expected for a hadronic
molecule, making this state a plausible double-bottom molecular
candidate within the model. In the $I(J^P)=1(1^+)$ calculation coupling
the $\Lambda_b\Sigma_b$, $\Lambda_b\Sigma_b^{*}$, and $\Sigma_b\Sigma_b$
channels, we find a bound state below the lowest threshold,
$\Lambda_b\Sigma_b$. Its wave function is dominated by that channel.
%%%We also find one resonance pole near each of the two higher thresholds, $\Lambda_b\Sigma_b^{*}$ and $\Sigma_b\Sigma_b$. The channel probabilities indicate that each pole is dominated by the channel associated with the nearby threshold. The finite widths and complex root-mean-square radii of these states distinguish them from stable bound states and, together with their channel compositions, support their interpretation as near-threshold resonance candidates.
We also find one resonance pole near each of the two higher thresholds, $\Lambda_b\Sigma_b^{*}$ and $\Sigma_b\Sigma_b$. Each pole is dominated by the channel associated with the nearby threshold. Their stability under complex scaling and their finite two-body widths support their interpretation as near-threshold resonance candidates.

In going from the double-bottom baryon-baryon sector to the hidden-bottom
baryon-antibaryon sector, the individual meson-exchange contributions
transform according to $G$ parity. The resulting effective interactions
differ appreciably between the two sectors. The single-channel calculation
for $\Lambda_b\bar{\Sigma}_b$ with $I^{G}(J^{PC})=1^{+}(0^{--})$ also
yields a bound state below threshold. Over the range of cutoff values
examined, its spatial extent is consistent with that expected for a
loosely bound hadronic molecule. For $I^{G}(J^{PC})=1^{+}(1^{--})$, we
couple the $\Lambda_b\bar{\Sigma}_b$, $\Lambda_b\bar{\Sigma}_b^{*}$,
and $\Sigma_b\bar{\Sigma}_b$ channels. The state associated with the pole
near the lowest threshold is dominated by $\Lambda_b\bar{\Sigma}_b$ and
is a candidate for a bound hidden-bottom molecule. 
%%% The resonance pole near the $\Sigma_b\bar{\Sigma}_b$ threshold is dominated by that channel, with contributions from both $S$ and $D$ waves. In contrast to the double-bottom sector, we find no resonance pole near the intermediate threshold in the cutoff range examined. 
Within the cutoff range examined, we find a resonance candidate near the $\Sigma_b\Sigma_b$ threshold in the double-bottom sector and one near the $\Sigma_b\bar{\Sigma}_b$ threshold in the hidden-bottom sector. We also find a pole near the $\Lambda_b\Sigma_b^*$ threshold, but no corresponding pole near the $\Lambda_b\bar{\Sigma}_b^*$ threshold.

For the weakest-binding solutions listed in
Tabs.~\ref{tab:bottom-single-channel}--\ref{tab:bottom-bar-coupled-channel},
the binding energies are $2.10$ and $2.20~\mathrm{MeV}$
in the double-bottom single- and coupled-channel systems,
respectively, and $2.20$ and $2.10~\mathrm{MeV}$
in the corresponding hidden-bottom systems.
Their root-mean-square radii are $3.55$, $3.60$, $3.71$,
and $3.97~\mathrm{fm}$, respectively.
The small binding energies and relatively large spatial
extensions support their interpretation as loosely bound
hadronic molecular candidates within the present model.

Our results indicate that neither attraction in a single diagonal
potential nor proximity of a pole mass to a two-body threshold is
sufficient to identify a six-quark molecular candidate.
For bound states, we assess their molecular character using
the binding energies, channel probabilities, root-mean-square
radii, and cutoff dependence. For resonances, we focus primarily
on the pole positions relative to the corresponding thresholds,
the finite two-body widths, and the stability of the poles
under changes in the complex scaling angle.
The relative channel contributions provide supplementary
information on the composition of the complex-scaled eigenvectors.

By these criteria, the weakly bound states dominated by
$\Lambda_b\Sigma_b$ in the double-bottom sector and
$\Lambda_b\bar{\Sigma}_b$ in the hidden-bottom sector
are the stronger molecular candidates.
The structures near the $\Lambda_b\Sigma_b^{*}$,
$\Sigma_b\Sigma_b$, and $\Sigma_b\bar{\Sigma}_b$
thresholds exhibit coupled-channel effects and are
tentatively identified as near-threshold resonance
candidates within the present phenomenological model.

The predicted pole positions depend on the cutoff parameter, coupling
constants, and form factor in the one-boson-exchange model, as well as
on the approximation of treating the constituent baryons as stable.
Our two-body coupled-channel calculation does not explicitly include the
three-body pion-emission cut associated with $\Sigma_b^{(*)}\to\Lambda_b\pi$.
The calculated resonance widths are therefore effective widths within
this framework. A determination of the full physical decay widths would
also have to account for the omitted three-body contribution. Further
tests using effective field theory, three-body dynamics, lattice QCD, or
amplitude analyses of experimental data could help establish whether
these near-threshold structures correspond to double-bottom or
hidden-bottom six-quark molecules. Taken together, our results suggest
that bottom baryon-baryon and baryon-antibaryon systems are promising
sectors in which to search for heavy-flavor six-quark molecules. These
predictions may help guide future searches for such exotic hadrons at
LHCb.

\begin{acknowledgments}

X.-H. Z. is especially grateful to Jun-chao Su for his
invaluable guidance, generous assistance, and sustained
support throughout this work. X.-H. Z. also sincerely
thanks Qing-fu Song for helpful discussions and constructive
suggestions in resolving difficulties encountered during
the research. This work was supported by the startup
research funds of Henan University.

\end{acknowledgments}

%%%\vspace{3mm}
%%%\appendix

\bibliographystyle{apsrev4-2}
\bibliography{main} 

\end{document}